\documentclass[runningheads]{llncs}

\usepackage{cite}
\usepackage[T1]{fontenc}
\usepackage{lmodern}
\usepackage[utf8]{inputenc}
\usepackage{amsmath,amssymb}
\usepackage{booktabs}
\usepackage{multirow}
\usepackage{xspace}
\usepackage{xcolor} 
\usepackage{colortbl}
\definecolor{clauseA}{HTML}{DCEAF7}
\definecolor{clauseB}{HTML}{FBE3C8}
\usepackage{graphicx}
\usepackage{wrapfig}
\usepackage{tikz}
\usetikzlibrary{arrows.meta,positioning,fit,calc}
\usepackage{pgfplots}
\pgfplotsset{compat=1.16}
\usepgfplotslibrary{groupplots}
\usepackage{listings}
\usepackage{microtype}
\usepackage{hyperref}
\usepackage[capitalise,noabbrev]{cleveref}
\hypersetup{colorlinks=true,linkcolor=blue!60!black,citecolor=blue!60!black,urlcolor=blue!60!black}

\newcommand{\tool}{\textsf{TinyLRAT}\xspace}
\newcommand{\rupair}{\textsf{tinylrat-air}\xspace}
\newcommand{\ruprec}{\textsf{tinylrat-rec}\xspace}
\newcommand{\zkprover}{ZK-ProVer\xspace}
\newcommand{\zkunsat}{ZKUNSAT\xspace}
\newcommand{\cadical}{CaDiCaL\xspace}
\newcommand{\F}{\mathbb{F}}
\newcommand{\Fp}{\F_p}
\newcommand{\Fext}{\F_{p^4}}
\newcommand{\bus}[1]{\textsf{#1}}

\newcommand{\KB}{\,KB\xspace}
\newcommand{\MB}{\,MB\xspace}
\newcommand{\GB}{\,GB\xspace}

\makeatletter
\renewcommand\paragraph{\@startsection{paragraph}{4}{\z@}%
  {-8\p@ \@plus -2\p@ \@minus -2\p@}%
  {-0.5em \@plus -0.22em \@minus -0.1em}%
  {\normalfont\normalsize\itshape}}
\renewcommand\section{\@startsection{section}{1}{\z@}%
  {-14\p@ \@plus -3\p@ \@minus -3\p@}%
  {12\p@ \@plus 4\p@ \@minus 4\p@}%
  {\normalfont\large\bfseries\boldmath
   \rightskip=\z@ \@plus 8em\pretolerance=10000 }}
\renewcommand\subsection{\@startsection{subsection}{2}{\z@}%
  {-14\p@ \@plus -3\p@ \@minus -3\p@}%
  {8\p@ \@plus 4\p@ \@minus 4\p@}%
  {\normalfont\normalsize\bfseries\boldmath
   \rightskip=\z@ \@plus 8em\pretolerance=10000 }}
\makeatother
\begin{document}

\title{Succinct Certificates for Boolean Unsatisfiability:\\Tiny LRAT Proofs using STARKs}
\titlerunning{Succinct Certificates for Boolean Unsatisfiability}

\author{Guy Katz\orcidID{0000-0001-5292-801X}}
\authorrunning{G. Katz}
\institute{The Hebrew University of Jerusalem, Jerusalem, Israel\\\email{g.katz@mail.huji.ac.il}}

\maketitle

\begin{abstract}
  Proofs of unsatisfiability produced by modern SAT solvers can be
  gigabytes long, and checking one takes time linear in its length and
  requires access to the entire proof. We show how to turn an LRAT
  proof of unsatisfiability into a \emph{succinct} certificate: a
  non-interactive STARK argument whose size and verification time do
  not depend on the length of the LRAT proof. The core of the
  construction is a dedicated algebraic intermediate representation
  (AIR) that checks reverse unit propagation (RUP) steps directly,
  without unfolding them into binary resolution. Long proofs are split
  into chunks that are proved independently and then combined by
  recursive verification into a single proof. We prove the AIR sound
  and implement the construction in our open-source prover \tool. \tool
  certifies 118 of the 125 proofs that \cadical produces within 5 minutes for a
  random sample of 400 SAT Competition instances, of up to 3.8\GB of LRAT, with
  certificates of a few hundred kilobytes that are verified in milliseconds
  to seconds, depending on the size of the formula. This is up to 3,900 times
  faster than the verified checker \textsf{cake\_lpr}. In exchange, proving
  costs much more than checking.

\end{abstract}

\section{Introduction}
\label{sec:intro}

When a SAT solver reports that a formula is unsatisfiable, the answer is only
as trustworthy as the solver. Since 2013 the SAT Competition has required
solvers to emit proofs of unsatisfiability, and clausal proof formats such as
DRAT~\cite{WetzlerHH14} and LRAT~\cite{Cruz-FilipeHHKS17} are now supported
by all major solvers and checked by formally verified
checkers~\cite{Cruz-FilipeHHKS17,Lammich20,TanHM21}. These proofs have a
cost: they are long. The proof of the Boolean Pythagorean triples problem is
200\,TB~\cite{HeuleKM16}, the proof of Schur number five is
2\,PB~\cite{Heule18}, and even ordinary competition instances routinely yield
proofs of many gigabytes. Whoever wants to trust such a result must either
trust the solver, or obtain the proof and spend time and memory linear in its
length to check it. For the largest results this is not an option even for
the authors: the full proofs of the Pythagorean triples and Schur number five
were not kept. More commonly, a third party (a reviewer, a customer of a
verification service, a competition organiser) would have to download a
proof of many gigabytes and rerun a checker for every result, or trust
whoever ran the checker.

Can a verifier check a long proof without reading all of it? The naive
idea is to spot-check it: pick a few random steps and check only those. This
fails, because a proof of a false claim may be wrong in a single step out of
billions, and random samples will almost surely miss that
step. Fortunately, complexity
theory offers a way to circumvent this. Interactive proofs and probabilistically
checkable proofs (PCPs) first \emph{encode} the computation algebraically,
typically by low-degree polynomials, so that the correctness of all steps
becomes a polynomial identity. A single wrong step makes the identity false,
and since two distinct low-degree polynomials agree on only a few points, the
identity then fails at almost every point: the encoding smears the error over
the whole proof, so a few random samples catch it with high probability.
With this idea, interactive proofs can verify all of
PSPACE~\cite{LundFKN92,Shamir92}, and the PCP
theorem~\cite{BabaiFLS91,AroraS98,AroraLMSS98} shows that a suitably
encoded proof can be checked by reading only a \emph{constant} number of its
bits. Kilian's and Micali's constructions~\cite{Kilian92,Micali00} replace
the long encoded proof by a short cryptographic commitment to it, which
yields arguments whose verification time is polylogarithmic in the length of
the computation.

For a long time these results were primarily of theoretical
interest. Recently, Czerner, Esparza, Krasotin and
Krauss~\cite{CzernerEKK26} designed a practical interactive proof
system for UNSAT based on Davis-Putnam resolution, and identified
proof systems for CDCL and LRAT as open problems. In parallel, the
cryptography community has turned these ideas, in the form of
interactive oracle proofs~\cite{Ben-SassonCS16}, into practical
systems. The best known are
STARKs~\cite{Ben-SassonBHR18,Ben-SassonBHR18fri}: a prover runs a
computation and outputs a short proof that it was carried out
correctly, and a verifier checks this proof in milliseconds without
rerunning the computation.

\paragraph{This paper.} Building on these  recent advances, 
we propose a construction, with a soundness proof and an
implementation, \tool, that produces a
non-interactive, succinct certificate for an LRAT proof of unsatisfiability.
Given a CNF formula $F$ and an LRAT proof $P$, the prover produces a STARK
proof $\pi$ of the statement ``$F$ is unsatisfiable''. The verifier reads
$F$ and $\pi$, but not $P$. On our benchmarks, $\pi$ is a single aggregated proof of about
330\KB, plus a separate proof of 50--350\KB for the table of $F$'s clauses,
which binds $\pi$ to $F$. Verification then takes
tens of milliseconds plus a pass over $F$, whether $P$ is 2\KB or 3.8\GB long.

The price is paid by the prover: proving takes two to three orders of
magnitude longer than native checking (17--349 times \textsf{cake\_lpr},
155--1,190 times lrat-check), which is the cost of the
cryptographic operations (polynomial encoding, hashing and
commitments). The approach is therefore suited to
\emph{delegation}. Whoever produces the proof (e.g., a solver run in
the cloud) also produces the certificate, once, and every later
verifier pays tens of milliseconds and a few hundred kilobytes instead
of a download and a linear check. The work is highly parallelizable:
the LRAT proof is split into chunks that are proved independently on
separate cores or machines, and recursion merges their proofs into one
root proof. The cluster or cloud machines that ran the solver can thus
also produce the certificate.

The closest prior work, \zkprover~\cite{KeWLL25}, checks binary resolution
proofs using the Plonky3 STARK library. It proves the whole proof as one STARK, so its prover
memory grows linearly with the proof, while the certificate grows only
polylogarithmically;
chunking and recursion keep our root proof at about 330\KB and prover memory
growing only slowly with the proof. On the same machine, \tool proves \zkprover's own resolution proof of
its largest benchmark 7 times faster, because it uses narrow rows rather than
rows padded to the widest clause, and 168 times faster when it
proves the solver's LRAT proof instead (prover time only), whose RUP steps need no unfolding into
resolution. Other prior work includes \zkunsat~\cite{LuoAHPTW22}
and its successors, which are interactive (prover and verifier exchange messages
online) and designated-verifier (only the party that took part is convinced),
with communication linear in the proof,
whereas \tool is non-interactive.

\paragraph{Contributions.}
\begin{enumerate}
\item \textbf{A direct AIR for RUP} (\cref{sec:air}). An AIR describes a
  computation as a table (the trace) with small polynomial constraints between
  adjacent rows. We propose an AIR that has one narrow trace row per
  literal of the derived clause and of each hint clause, with no padding to a
  maximal clause width. Deletions are ignored, so the clause database becomes
  write-once memory checked by one lookup argument, and unit propagation is
  checked against a step-local set of falsified literals with timestamps.
\item \textbf{Continuations and recursion} (\cref{sec:chunks,sec:recursion}):
  the trace is cut into chunks at step boundaries, linked only by the clause
  bus under global challenges, and folded by recursive verification into a
  root proof of constant size. Proving is thus highly parallelizable.
\item \textbf{Soundness} (\cref{sec:soundness}, \cref{app:proof,app:validation}): a
  proof that every accepted trace certifies unsatisfiability, under
  side conditions that the verifier checks. We also validate this
  claim through attacks, ablations, fuzzing, and a bounded SMT model of
  the AIR.
\item \textbf{Implementation and evaluation} (\cref{sec:impl,sec:eval}):
  \tool is built on top of the Plonky3 STARK framework~\cite{Plonky3}. It is
  51--1,540 times faster end to end than the natural baseline that also yields
  succinct proofs, an LRAT checker in the RISC Zero zkVM~\cite{BruestleG23}, on
  SAT Competition proofs of 1\MB or more (the AIR alone: 930--3,500 times). Compared to other
  dedicated tools, it is 7 times faster than \zkprover on
  the same resolution proof and 168 times faster on the solver's LRAT proof.
  It certifies 118 of 125 sampled SAT Competition proofs, of up to
  3.8\GB, within 15\GB of memory, with verification up to 3,899$\times$ faster
  than the formally verified checker \textsf{cake\_lpr}~\cite{TanHM21}.
\end{enumerate}

\tool is open source under the MIT and Apache-2.0 licenses. The code, the
measurements and an artifact will be released with the final version of
this paper.

\section{Background}
\label{sec:background}

\paragraph{CNF, RUP and LRAT.}
A Boolean formula $F$ in conjunctive normal form is a set of clauses $C_1,\dots,C_n$,
each a set of literals over variables $1,\dots,V$; a literal is a nonzero
integer, and $-x$ is the negation of $x$. A clause $C$ is a \emph{reverse
unit propagation} (RUP) consequence of a clause set $\Delta$ if unit
propagation on $\Delta \cup \{\{-\ell\} \mid \ell\in C\}$ derives a
conflict~\cite{GoldbergN03,VanGelder08}. RUP consequences are logical
consequences, so a sequence $C_{n+1},\dots,C_m$ in which each clause is RUP
with respect to $F$ and the earlier clauses, and $C_m=\emptyset$, proves that
$F$ is unsatisfiable. We call such a sequence a \emph{proof of unsatisfiability}.

In the LRAT format~\cite{Cruz-FilipeHHKS17}, each step
carries a clause identifier, the clause, and a list of \emph{hints}: the
identifiers of the clauses that become unit, in order, followed by the clause
that becomes falsified. Checking a step is then linear in the total size of
the hint clauses and needs no search.

For example, let $F=\{C_1,C_2,C_3\}$ with $C_1=\{1,2\}$, $C_2=\{-1,2\}$
and $C_3=\{-2,3\}$. The clause $C_4=\{2\}$ is RUP with respect to $F$:
assuming $-2$ makes $C_1$ unit, which forces $1$, and then $C_2$ is
falsified. Its LRAT line is \mbox{\texttt{4 2 0 1 2 0}}: identifier~4, the
clause~$\{2\}$, and the hints $C_1$ (unit) and $C_2$ (falsified). The
0s act as delimiters. $C_3$
plays no role, so it is not among the hints.
LRAT also has deletion lines and RAT steps, which add clauses that
preserve satisfiability but not equivalence, e.g., fresh
definitions~\cite{JarvisaloHB12}. \tool supports RUP steps and deletions, but
not RAT steps. This suffices for modern solvers that emit pure-RUP LRAT
directly (e.g., \cadical~\cite{BiereFFFFP24}); DRAT proofs can be converted
to LRAT with \textsf{drat-trim}~\cite{WetzlerHH14}.

\paragraph{Arguments and security levels.}
An LRAT checker reads the whole proof. The systems used here let a
verifier inspect only a few randomly chosen positions of a long object
to which the prover is cryptographically bound, and accept on that
basis. Thus, they are \emph{arguments}: a false statement can be accepted,
but only with tiny probability, unless the prover can break a hash function. The strength
of such schemes is measured in bits: $\lambda$-bit security means that
a cheating prover needs about $2^\lambda$ hash evaluations to
succeed. For deployed STARKs, the security level at practical
parameters is \emph{conjectured}, with hash functions modelled as
random oracles; proven bounds are weaker (see \cref{sec:soundness}).

\paragraph{AIRs: computations as tables.}
An \emph{algebraic intermediate representation} (AIR) describes a
computation as a \emph{trace}: a matrix with $N$ rows and a fixed
number of columns.  Each column is a variable (a register) of the
computation, and each row holds the values of all variables at one
step, so row~$i$ is the state after step~$i$.  Steps are small: in our
AIR, a row handles one literal of one clause, so a RUP step spans
several rows (\cref{sec:air}).

A trace has two kinds of constraints associated with it:
\emph{transition} constraints relate every row~$i$ to row~$i+1$, and
\emph{boundary} constraints fix values in the first and last rows.  In
verification terms, the trace is an execution log, the transition
constraints are a transition relation checked on every pair of
adjacent rows, and the boundary constraints are the initial and final
conditions.

Constraints are given as polynomials: for example, a transition
constraint is a polynomial $P(\vec x,\vec x')$ over a row and the next
row that is zero iff the step is valid; e.g., $(1-s)(y'-y)=0$, for a
bit~$s$, says that $y$ can change only if $s=1$. Products of bits act as
conjunctions and $1-b$ as negation, so finite-state rules are
expressible.  Polynomial coefficients are elements of a finite field
$\Fp$, the integers modulo a prime $p$. Arithmetic wraps around at
$p$, so a negative literal $-x$ is stored as $p-x$, and an inequality
such as $h<s$ is not a polynomial equation and must be checked
separately (by a range lookup). 

\begin{wrapfigure}[6]{r}{0.17\textwidth}
\vspace{-10pt}\centering\small
\setlength{\tabcolsep}{5pt}
\begin{tabular}{@{}ccc@{}}
\toprule
row & $s$ & $y$ \\
\midrule
0 & 1 & 0 \\
1 & 0 & 1 \\
2 & 1 & 1 \\
3 & 1 & 2 \\
\bottomrule
\end{tabular}
\end{wrapfigure}
\paragraph{Example.}
The trace on the right, with columns $s$ and $y$, proves that the bits
$s_0,\dots,s_3$ ($s_i$ is the value of $s$ in step $i$) contain exactly $3$ ones.
Every row satisfies $s\cdot(s-1)=0$, which holds only for $s\in\{0,1\}$,
and every pair of adjacent rows satisfies the transition constraint
$y'-y-s=0$, a stronger form of $(1-s)(y'-y)=0$ above: $y$ counts the ones
before the current row. The boundary constraints are $y=0$ in the first row
and $y+s=3$ in the last. A prover who claims that $4$ ones appear must
violate one of the constraints in some row, e.g., increase $y$ in a row
with $s=0$. Our AIR for RUP (\cref{sec:air}) works in the same way, with
one row per literal read by the checker.

\paragraph{STARKs.}
A STARK~\cite{Ben-SassonBHR18} lets a prover convince a verifier that it
knows a trace satisfying the constraints, without sending it. We use STARKs
as a black box, as provided by Plonky3~\cite{Plonky3}; they are covered in
depth in~\cite{Thaler22}, and \cref{app:stark} gives a short sketch. In
brief, each column becomes a polynomial, and a constraint holds on all rows
iff a certain quotient polynomial exists. The prover \emph{commits} to the
columns and the quotient by publishing the root of a Merkle tree over their
evaluations on a larger domain (the \emph{low-degree extension}), which binds
it to the whole table. The verifier checks the constraints at a few random
points, and uses FRI~\cite{Ben-SassonBHR18fri} to check that the committed data is
of low degree. Its random choices are derived from hashes of the prover's
messages (the Fiat-Shamir transform~\cite{FiatS86}), so the proof is a
single string that anyone can check later, of size $O(\log^2 N)$ and
verified in time $O(\log^2 N)$. Security is set by the \emph{blowup} (how
far columns are extended), the number of FRI queries, and bits of
\emph{proof-of-work}. \emph{Preprocessed} columns are fixed in advance and
committed by the verifier itself, so they act as a verification key.
\emph{Public values} are numbers that the proof exposes and the verifier
checks against the statement, such as the number of clauses of $F$. Several
AIRs (``tables'') can share one batch STARK.

\paragraph{Buses.}
AIR constraints relate only adjacent rows, but checking a RUP step
needs non-local reads: a hint may name a clause derived millions of
rows earlier.  Such reads are provided by \emph{buses}, much like
memory-consistency checks in processor verification, where reads and
writes are logged and the two logs are compared as multisets. Each row
may \emph{send} or \emph{receive} tuples on a bus, and a lookup
argument, LogUp~\cite{Haboeck22}, checks that every received tuple was
sent, i.e., that the two multisets match. In the STARK, a bus is not a
separate object: each table declares the tuples it sends and receives as
expressions over its ordinary columns, together with a multiplicity column,
and the framework does the rest. \Cref{app:logupmath} gives the details.

\paragraph{Recursion.}
A STARK verifier is itself a computation, so it can be expressed as an AIR
or circuit and proved: a \emph{recursive} proof attests that a given proof
was accepted, and its size does not depend on that proof. We use this in two
ways. A long trace is cut into chunks that are proved separately
(\emph{continuations}, much like checkpointing a long run), and the chunk
proofs are folded pairwise into a single proof (\emph{aggregation}).

\section{Design}
\label{sec:design}

This section describes how \tool turns an LRAT proof into a STARK proof.
Two things have to be fixed: the statement that is proved, and the AIR whose
accepting traces encode valid proofs. The statement (\cref{sec:statement}) is
simply that the formula $F$ held by the verifier is unsatisfiable; the
subtlety is that the LRAT proof is a private input of the prover, so the
STARK proof must be bound cryptographically to $F$. The AIR
(\cref{sec:air}) is where most of the design effort goes, and there the main
challenge is efficiency. Prover time and memory grow with the size of the
trace, so we want an AIR in which every LRAT step is encoded in as few rows as
possible, ideally one row per literal that the checker reads, with no rows
spent on bookkeeping.

Our AIR avoids this overhead by exploiting the structure of RUP checking.
The first observation is that the clause database is write-once. Deletions do
not affect soundness, so once they are ignored every clause is written exactly
once, by the step that derives it, and is never modified afterwards. Reading a
hint then becomes a plain lookup into an append-only table over a bus
(the \emph{clause bus}), and no read-write
memory argument is needed; this was the obstacle that kept \zkprover from
supporting RUP~\cite{KeWLL25}. The partial assignment is simpler still, since
within a step it only grows. Instead of an array of truth values, we represent
it as the set of falsified literals: when propagation forces a literal~$u$
true, $\neg u$ joins the set. Rows send literals to this set and receive them
from it over a bus, membership is all a row needs to check, and the set
vanishes at the end of the step. What remains is to rule out circular
reasoning: propagation is valid only if every literal was falsified
\emph{before} it is used, so that, for example, a clause cannot justify its
own unit. To impose chronological order, each falsified literal is tagged
with the row that falsified it, and a range check against the start of the
hint group that reads it rules out every circular justification.

\begin{figure}[t]
\centering
\resizebox{\textwidth}{!}{%
\begin{tikzpicture}[
  font=\scriptsize,
  box/.style={draw,rounded corners=2pt,align=center,minimum height=6mm,inner sep=2pt},
  pf/.style={draw,fill=blue!8,rounded corners=2pt,align=center,minimum width=7mm,minimum height=5mm,inner sep=1pt},
  arr/.style={-{Latex[length=1.6mm]}}]
\node[box] (cnf) {CNF $F$};
\node[box,below=3mm of cnf] (solver) {solver\\(e.g., \cadical)};
\node[box,right=4mm of solver] (lrat) {LRAT $P$};
\node[box,right=4mm of lrat] (wit) {witness gen.\\(build rows)};
\draw[arr] (cnf) -- (solver);
\draw[arr] (solver) -- (lrat);
\draw[arr] (lrat) -- (wit);
\node[box,fill=gray!10,right=6mm of wit,yshift=4mm,text width=31mm] (pre) {preprocessed columns\\(formula table, from $F$)};
\node[box,fill=blue!8,below=1mm of pre,text width=31mm] (tr) {committed columns\\(RUP trace, multiplicities)};
\node[below=0mm of tr] {trace};
\draw[arr] (cnf.east) -| (pre.north);
\draw[arr] (wit.east) -- (tr.west);
\node[pf,fill=red!12,right=6mm of $(pre.east)!0.5!(tr.east)$,minimum height=12mm] (pi) {one\\STARK\\proof $\pi$};
\draw[arr] (pre.east) -- (pre.east-|pi.west); \draw[arr] (tr.east) -- (tr.east-|pi.west);
\node[box,right=5mm of pi] (ver) {verifier checks $\pi$\\against the root\\of $F$'s columns,\\recomputed from $F$};
\draw[arr] (pi) -- (ver);
\draw[arr,dashed] (cnf.north) -- ++(0,2mm) -| (ver.north);
\end{tikzpicture}}
\caption{The monolithic pipeline. The witness generator (untrusted code that
computes the trace) builds the RUP trace from the LRAT proof. The
formula table is written into preprocessed columns, which depend only on $F$;
the verifier, who knows $F$, computes their Merkle root itself and checks the
single STARK proof $\pi$ against it. \Cref{sec:scaling} replaces the single
proof by chunks and recursion (\cref{fig:pipeline}).}
\label{fig:monolithic}
\end{figure}
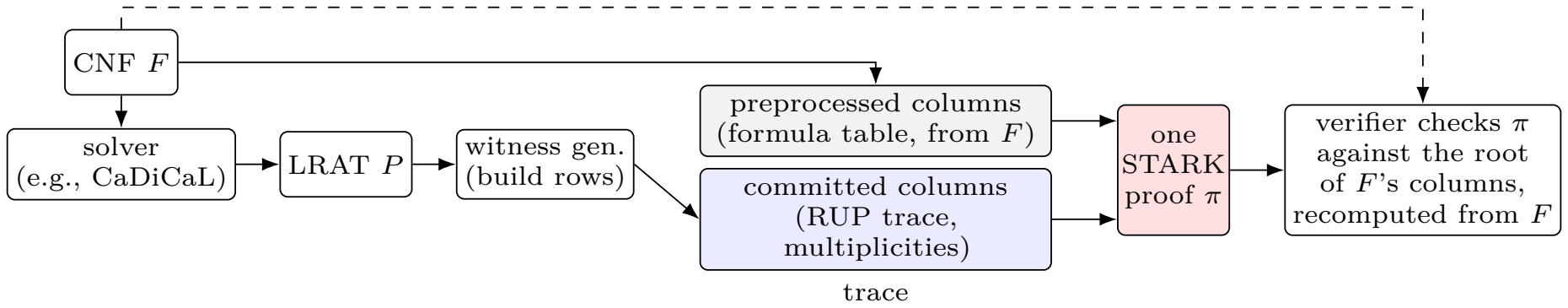

Together, these choices make the trace essentially the proof
itself. There are rows only for the literals of each derived clause
and of its hint clauses, with no rows for intermediate computation and
no padding to the widest clause, so the trace is linear in the total size of
the derived clauses and of the clauses that their hints cite. \Cref{fig:monolithic} shows the resulting monolithic pipeline,
in which the whole trace is proved as one STARK. Since steps interact
across step boundaries only through the clause bus, the trace can also
be cut between any two steps; \cref{sec:scaling} uses this to prove
chunks independently and aggregate them by recursion.

\subsection{The Statement}
\label{sec:statement}

The verifier holds the formula $F$ (with $n$ clauses), and the
statement is simply ``$F$ is unsatisfiable''. The LRAT proof is a
private input of the prover that the verifier never reads directly
(although it is not hidden in the zero-knowledge sense; see \cref{app:impl}). Thus, as part
of the proof scheme, the proof must be cryptographically bound to $F$,
to persuade the verifier that the correct formula was solved.

The formula $F$ is known in advance to the verifier as well as to the
prover. The prover writes $F$ into \emph{preprocessed} columns of the
trace, one row per literal, and these rows send the clauses of $F$ on
the clause bus, from which every hint that cites an input clause must
read (\cref{sec:air}).  Unlike the other columns, of which the
verifier sees only the cryptographic commitment (the Merkle root) that
the prover sends, these columns are determined by $F$ alone, so the
verifier can compute their Merkle root itself; this root acts as a
verification key for $F$. Every value of $F$ that the verifier opens
at its random query points is checked against this root, and the
constraints guarantee that the rest of the proof used exactly these
clauses. Hence, with overwhelming probability, the proof is about the
formula $F$ that the verifier holds.  This process holds in the
monolithic AIR case; \Cref{sec:chunks} describes the necessary
adjustments when using the chunked version.

\subsection{An AIR for RUP}
\label{sec:air}

\paragraph{Preprocessing.} We assume that the LRAT proof numbers the
clauses as follows: the clauses of $F$ get identifiers $1,\dots,n$, and the
$k$-th addition step gets identifier $n+k$, so that step numbers and clause
identifiers coincide. Deletion lines are dropped (see below).

\paragraph{Tables.} The AIR consists of two tables that share three buses
(\cref{tab:buses}).
The \emph{formula table} has one row per literal occurrence in $F$, with
preprocessed columns $(\mathit{id},\mathit{pos},\mathit{lit},\mathit{last})$:
the clause identifier, the position of the literal in the clause, the
literal, and a flag for the last literal of the clause. The prover adds only
a multiplicity column, which records how many times the clause is used in
the proof, i.e., how many times this row is read from the clause bus by a
hint.
The \emph{RUP table} (18 columns) contains the entire witness and nothing
else. For each step, it has one \textsc{lit} row per literal of the derived
clause, followed by \emph{hint groups}: for each hint, one \textsc{hint} row
per literal of the hint clause. There are no rows for intermediate
computation. \Cref{app:air} lists all columns and constraints.

\begin{table}[t]
\centering
\caption{Buses of the RUP AIR. All three are checked with LogUp.}
\label{tab:buses}
\setlength{\tabcolsep}{3pt}\scriptsize
\begin{tabular}{@{}llll@{}}
\toprule
Bus & Tuple & Sent by & Received by \\
\midrule
\bus{CL} (clauses) & $(\mathit{id},\mathit{pos},\mathit{lit},\mathit{last})$
  & formula table; \textsc{lit} rows & every \textsc{hint} row \\
\bus{FL} (falsified) & $(\mathit{step},x,t)$
  & \textsc{lit} rows ($x=\ell$); & non-unit \textsc{hint} rows \\
  & & unit of each hint ($x=-u$) & \\
\bus{RG} (range) & $v\in[0,N)$ & row counter (as table)
  & $g-t-1$; $\mathit{step}-\mathit{hint}-1$ \\
\bottomrule
\end{tabular}
\end{table}

\paragraph{The clause bus \bus{CL}.} Every \textsc{hint} row receives the
tuple $(\mathit{id},\mathit{pos},\mathit{lit},\mathit{last})$ of the literal
it reads. Tuples are sent by the formula table and by the \textsc{lit} rows
of the RUP table: a
derived clause is ``written'' to the clause database by the step that derives
it, with $\mathit{id}=\mathit{step}$. A hint group must read positions
$0,1,2,\dots$ in order until a row with $\mathit{last}=1$; since
$\mathit{last}$ is part of the tuple, a prover cannot read a strict prefix of
a clause and pretend that it is the whole clause.

\paragraph{The falsified-literal bus \bus{FL}.} RUP assumes the negation of
the derived clause and propagates. We represent the partial assignment of a
step as a \emph{set of falsified literals}, local to the step. A
\textsc{lit} row with literal $\ell$ sends $(\mathit{step},\ell,\mathit{row})$:
``$\ell$ is false in this step since row $\mathit{row}$''. Within a hint
group, at most one row is flagged as the \emph{unit} $u$; it sends
$(\mathit{step},-u,\mathit{row})$, because after propagation $u$ is true and
$-u$ is false. Every other row of the hint group with literal $x$ receives
$(\mathit{step},x,t)$ for a prover-chosen $t$, i.e., it must show that $x$
was falsified earlier in the same step. A hint group without a unit is a
\emph{conflict}: all its literals are false, so the step is complete and the
next row starts a new step.

\paragraph{Timestamps and the range bus \bus{RG}.} Without timestamps, the
set of falsified literals could justify itself: on the satisfiable formula
$\{a\lor\neg b,\ b\lor\neg a,\ \neg a\lor\neg b\}$, a prover could use the
first clause with unit $a$, citing $\neg b$ as false, and the second with
unit $b$, citing $\neg a$ as false; each justifies the other, and the third
clause is then a conflict. We therefore require $t<g$ for every received
\bus{FL} tuple, where $g$ is the first row of the receiving hint group
(a column that is constant within the group), by sending $g-t-1$ to the
range bus. Comparing with the group start rather than the current row
matters: with $t<\mathit{row}$, the literal $-u$ of a tautological clause
$u\lor-u$ could cite the falsity that the unit $u$ of the same group has just
established, so the clause would justify its own unit (\cref{app:validation}). Similarly, each hint must refer to an
older clause, enforced by $\mathit{step}-\mathit{hint}-1\in[0,N)$. The range
table is not a preprocessed column: it is the row-counter column itself, with
a multiplicity column. This keeps the verifier from having to commit to
anything of size $N$.

\begin{example}
\label{ex:trace}
Let $F=\{C_1,\dots,C_4\}$ with $C_1=a\lor b$, $C_2=a\lor\neg b$,
$C_3=\neg a\lor b$, $C_4=\neg a\lor\neg b$, and consider the LRAT proof
\texttt{5 a 0 1 2 0} and \texttt{6 0 5 3 4 0}. The RUP trace is
shown below. Step~5 assumes $\neg a$ (row 0). $C_1$ reads $a$ (false since
row 0) and has unit $b$, so $\neg b$ becomes false. $C_2$ is a conflict.
Step~6 derives the empty clause and thus has no \textsc{lit} rows.

The last two columns show each row's interaction with the buses. On
\bus{CL}, a tuple $(\mathit{id},\mathit{pos},\mathit{lit},\mathit{last})$
says that clause $\mathit{id}$ has literal $\mathit{lit}$ at position
$\mathit{pos}$, and whether it is the last one. Row~0 writes the derived
clause $C_5=a$ by sending $(5,0,a,1)$. Every \textsc{hint} row receives the
tuple formed by its own columns (for instance, row~1 receives $(1,0,a,0)$):
the tuples of $C_1,\dots,C_4$ are sent by the formula table, and row~5
receives the tuple that row~0 sent. On \bus{FL}, a tuple $(s,x,t)$ says that
literal $x$ is false in step $s$ since row $t$. Row~0 sends $(5,a,0)$, since
step~5 assumes $\neg a$, and row~2, the unit $b$ of $C_1$, sends
$(5,\neg b,2)$. Rows 1, 3 and~4 receive these tuples to show that their
literals are already false; the range bus checks that each $t$ precedes the
start of the receiving hint group (e.g., $t=2<3$ for row~4). A mark
$\times k$ on a send is its multiplicity: the tuple must be received exactly
$k$ times, and no mark means $k=1$. Row~0's tuple is received by rows 1
and~3, so it is sent $\times2$; the same holds for row~5 in step~6. Step~6 is similar: the
unit $a$ of $C_5$ makes $\neg a$ false at row~5, then $C_3$ makes $\neg b$
false at row~7, and $C_4$ is a conflict.\par\smallskip
\centering\scriptsize
\setlength{\tabcolsep}{3pt}
\begin{tabular}{@{}rrllrrrcll@{}}
\toprule
row & step & kind & id & pos & lit & last & unit & \bus{CL} & \bus{FL} \\
\midrule
0 & 5 & \textsc{lit}  & 5 & 0 & $a$      & 1 &   & send $(5,0,a,1)$ & send $(5,a,0)\times2$ \\
1 & 5 & \textsc{hint} & 1 & 0 & $a$      & 0 &   & recv & recv $(5,a,0)$ \\
2 & 5 & \textsc{hint} & 1 & 1 & $b$      & 1 & \checkmark & recv & send $(5,\neg b,2)$ \\
3 & 5 & \textsc{hint} & 2 & 0 & $a$      & 0 &   & recv & recv $(5,a,0)$ \\
4 & 5 & \textsc{hint} & 2 & 1 & $\neg b$ & 1 &   & recv & recv $(5,\neg b,2)$ \\
5 & 6 & \textsc{hint} & 5 & 0 & $a$      & 1 & \checkmark & recv & send $(6,\neg a,5)\times2$ \\
6 & 6 & \textsc{hint} & 3 & 0 & $\neg a$ & 0 &   & recv & recv $(6,\neg a,5)$ \\
7 & 6 & \textsc{hint} & 3 & 1 & $b$      & 1 & \checkmark & recv & send $(6,\neg b,7)$ \\
8 & 6 & \textsc{hint} & 4 & 0 & $\neg a$ & 0 &   & recv & recv $(6,\neg a,5)$ \\
9 & 6 & \textsc{hint} & 4 & 1 & $\neg b$ & 1 &   & recv & recv $(6,\neg b,7)$ \\
\bottomrule
\end{tabular}
\end{example}

\paragraph{The step state machine.} Transition constraints enforce the
shape of each step: \textsc{lit} rows first, then complete hint groups, at
most one unit per group, and a conflict group last. Step numbers are
consecutive and start at the public value $n+1$. Padding rows (to reach a
power of two) are allowed only after a step that derived the empty clause,
i.e., a step without \textsc{lit} rows. Finally, the literal $0$ is forbidden
in derived clauses via an inverse column: since $0=-0$, a zero literal would
be simultaneously true and false. Other values that are not variables of $F$
are harmless, as they behave like fresh variables.

\paragraph{Cost.} A step with derived clause $C$ and hints $H_1,\dots,H_k$
costs $|C|+\sum_i|H_i|$ rows, which is proportional to the size of the LRAT
line plus the sizes of the clauses it mentions. Empirically, this is about
0.6 rows per byte of LRAT (\cref{sec:eval}), with no padding to the
maximal clause width.

\section{Scaling: Chunking and Recursion}
\label{sec:scaling}

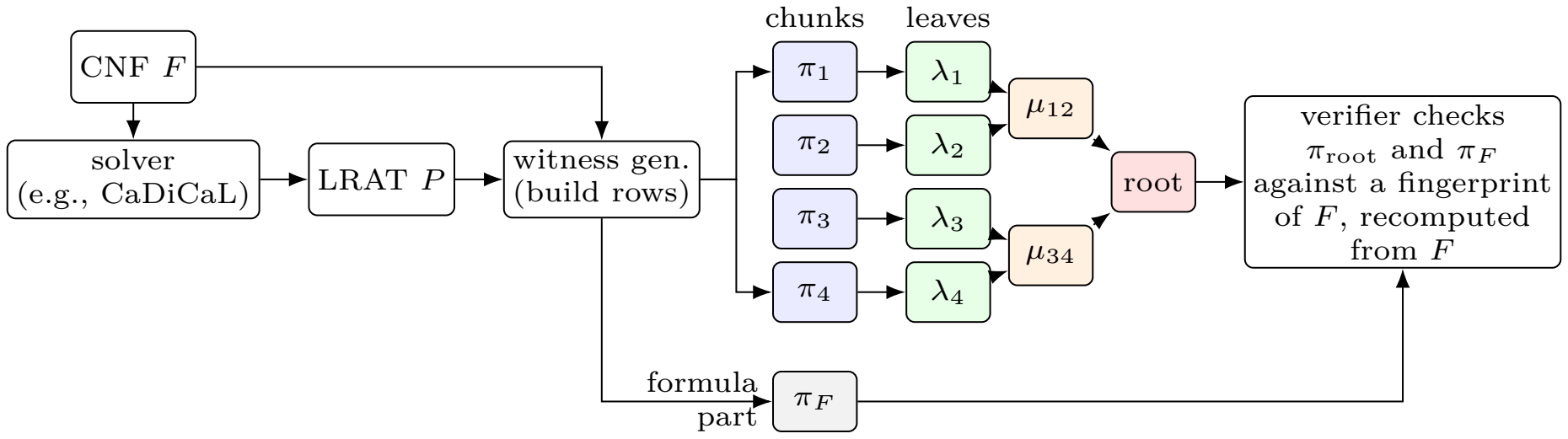
\begin{figure}[t]
\centering
\resizebox{\textwidth}{!}{%
\begin{tikzpicture}[
  font=\scriptsize,
  box/.style={draw,rounded corners=2pt,align=center,minimum height=6mm,inner sep=2pt},
  pf/.style={draw,fill=blue!8,rounded corners=2pt,align=center,minimum width=7mm,minimum height=5mm,inner sep=1pt},
  arr/.style={-{Latex[length=1.6mm]}}]
\node[box] (cnf) {CNF $F$};
\node[box,below=3mm of cnf] (solver) {solver\\(e.g., \cadical)};
\node[box,right=4mm of solver] (lrat) {LRAT $P$};
\node[box,right=4mm of lrat] (wit) {witness gen.\\(build rows)};
\draw[arr] (cnf) -- (solver);
\draw[arr] (solver) -- (lrat);
\draw[arr] (lrat) -- (wit);
\draw[arr] (cnf.east) -| (wit.north);
\node[pf,right=6mm of wit,yshift=9mm] (c1) {$\pi_1$};
\node[pf,below=1mm of c1] (c2) {$\pi_2$};
\node[pf,below=1mm of c2] (c3) {$\pi_3$};
\node[pf,below=1mm of c3] (c4) {$\pi_4$};
\node[above=0mm of c1] {chunks};
\draw[arr] (wit.east) -- ++(3mm,0) |- (c1.west);
\draw[arr] (wit.east) -- ++(3mm,0) |- (c4.west);
\node[pf,fill=green!10,right=4mm of c1] (l1) {$\lambda_1$};
\node[pf,fill=green!10,right=4mm of c2] (l2) {$\lambda_2$};
\node[pf,fill=green!10,right=4mm of c3] (l3) {$\lambda_3$};
\node[pf,fill=green!10,right=4mm of c4] (l4) {$\lambda_4$};
\node[above=0mm of l1] {leaves};
\foreach \i in {1,2,3,4} \draw[arr] (c\i) -- (l\i);
\node[pf,fill=orange!12,right=5mm of $(l1)!0.5!(l2)$] (m1) {$\mu_{12}$};
\node[pf,fill=orange!12,right=5mm of $(l3)!0.5!(l4)$] (m2) {$\mu_{34}$};
\node[pf,fill=red!12,right=5mm of $(m1)!0.5!(m2)$] (root) {root};
\draw[arr] (l1) -- (m1); \draw[arr] (l2) -- (m1);
\draw[arr] (l3) -- (m2); \draw[arr] (l4) -- (m2);
\draw[arr] (m1) -- (root); \draw[arr] (m2) -- (root);
\node[pf,fill=gray!10,below=4mm of c4] (fp) {$\pi_F$};
\node[left=0mm of fp,align=right] {formula\\part};
\draw[arr] (wit.south) |- (fp.west);
\node[box,right=4mm of root] (ver) {verifier checks\\$\pi_{\mathrm{root}}$ and $\pi_F$\\against a fingerprint\\of $F$, recomputed\\from $F$};
\draw[arr] (root) -- (ver);
\draw[arr] (fp.east) -| (ver.south);
\end{tikzpicture}}
\caption{The \tool pipeline. The witness generator (untrusted code that
computes the trace) builds the RUP trace from the LRAT proof,
and the trace is cut into chunks. Each chunk proof $\pi_j$
is checked by a leaf circuit that exports a state transition, and
a binary tree of merge circuits combines the transitions into a root proof.
The verifier checks the root proof, a small proof $\pi_F$ for the formula
table, and a fingerprint of $F$.}
\label{fig:pipeline}
\end{figure}

The monolithic AIR of \cref{sec:design} is proved as one STARK, so its prover
memory grows with the proof. This section splits the trace into chunks that
are proved independently (\cref{sec:chunks}) and aggregates the chunk proofs
by recursion into a constant-size root (\cref{sec:recursion});
\cref{fig:pipeline} shows the resulting pipeline.

\subsection{Continuations: Chunking at Step Boundaries}
\label{sec:chunks}

The monolithic AIR needs about 1.8\KB of prover memory per row, which limits
a 15\GB machine to roughly $8\cdot 10^6$ rows, i.e., at most tens of
megabytes of LRAT (\cref{sec:ablation}).
To remove this limit, we cut the RUP trace into chunks of $2^h$ rows
(in our experiments, $h=20$), always between steps, so a single RUP step must fit
in one chunk. In some cases, a bus has to cross chunks:
a hint may read a clause of $F$ or a clause derived in an earlier chunk, so
\bus{CL} is balanced globally, over all chunks and the formula table
together. Each chunk is
proved by a separate batch STARK of fixed height, with three changes to the
AIR:
\begin{enumerate}
\item The whole witness of chunk $j$ moves into a trace that the prover
  commits first, yielding a commitment $C_j$; the formula table yields $C_F$.
\item The commitments of the individual chunks, together with $F$, are
  hashed to derive one \emph{global} set of bus challenges, shared by all
  chunks. Thus neither $F$ nor any chunk can be chosen after the challenges
  are known (\cref{app:logupmath}).
\item Each chunk exports its partial \bus{CL} sum $S_j$ as a public value;
  the \bus{FL} and \bus{RG} sums must be zero within the chunk
  (see \cref{app:air}).
\end{enumerate}
The verifier checks $S_F+\sum_j S_j=0$, that the step ranges of
consecutive chunks are contiguous starting at $n+1$, and that the last
chunk derives the empty clause. Chunking also requires some
adjustments to the way the commitment to $F$ is constructed
(\cref{app:air}). In both the monolithic and the chunked version, the
verifier does $O(|F|)$ work on the formula, which dominates verification for
large formulas (\cref{sec:satcomp}), and work at most polylogarithmic in $|P|$
on the proof (constant in the chunked version).

\subsection{Recursion to a Constant-Size Root}
\label{sec:recursion}

After chunking, a certificate would consist of $k$ chunk proofs, each of
which the verifier would have to check. Recursion (\cref{sec:background})
replaces them by a single proof of constant size. A \emph{recursion
circuit} is a fixed program, itself proved with a STARK, that runs the STARK
verifier on one or more child proofs and outputs a short summary of what they
established; its proof thus attests that the children were accepted. We use
the circuits of Plonky3-recursion~\cite{Plonky3rec} and arrange them in a
binary tree (\cref{fig:pipeline}).

The summary that flows up the tree is a \emph{state transition}
$\sigma_{\mathrm{in}}\to\sigma_{\mathrm{out}}$ over a contiguous range of
chunks. A state records the next step number, whether the empty clause has
been derived, the running \bus{CL} sum, a running hash of the chunk
commitments, and the global challenges. A \emph{leaf} circuit verifies $m$
consecutive chunk proofs, checks that each chunk starts where the previous
one ended, and updates the state from the public values of each proof. A
\emph{merge} circuit verifies two child proofs and checks that the left one
ends in the state in which the right one starts. The tree has a fixed depth
$D$ and is padded with \emph{identity} leaves, which leave the state
unchanged, so that one root circuit, and one verification key, serves all
certificates. In our experiments, $h=20$, $m=8$ and $D=8$: the tree holds up to
$2^8\cdot 8=2{,}048$ chunks, more than the 1,920 that the soundness
condition of \cref{sec:soundness} admits.

The root proof is checked natively, and cheaply. Its initial state must start
at step $n+1$, with a zero sum and a hash chain that starts from the
commitment of the formula table, and
its final state must have derived the empty clause, with a sum that cancels
the formula table's sum $S_F$. The verifier re-derives the global challenges
from the final hash and the digest of $F$, checks that they equal the
challenges carried in the state, and verifies the formula proof $\pi_F$
directly. Since the challenges are checked only at the root, the circuits do
not depend on them; every chunk proof uses the same challenges, derived after
all commitments are fixed (phase~1) and before any chunk is proved
(phase~2). After that point, all chunk proofs, all leaves, and all nodes of a
tree level are independent and can be proved in parallel. \Cref{app:recursion}
gives the exact state, the constraints of the leaf, merge and root checks,
the security parameters of the recursion layer, and the cost trade-off behind
multi-chunk leaves.

\section{Soundness}
\label{sec:soundness}

The security of \tool rests on two layers. The cryptographic layer is the
batch STARK, LogUp, and the recursive verifier of Plonky3; we rely on their
standard (conjectured) soundness and do not reprove it. The layer that is
specific to \tool is the AIR: we must show that \emph{any} trace that
satisfies the constraints and balances the buses certifies
unsatisfiability. Bugs in this layer (a missing constraint) are the typical
failure mode of hand-written AIRs, which is why we complement the argument
below with systematic testing (\cref{app:validation}).

\begin{theorem}[AIR soundness]
\label{thm:air}
Let $F$ be a CNF with $n$ clauses over $V<(p-1)/2$ variables. Suppose a
(possibly chunked) RUP trace with $k$ chunks of $2^h$ rows, $k\cdot 2^h<p$,
and at most $p-2^{30}$ steps satisfies all transition constraints, the buses
\bus{CL}, \bus{FL} and \bus{RG} balance (their LogUp sums are zero), and the
last step derives the empty clause. Then, except with negligible probability
over the LogUp challenges, $F$ is unsatisfiable.
\end{theorem}

\Cref{app:proof} gives the proof and explains why the side conditions are
checked by the verifier. The condition $k\cdot 2^h<p$ limits a
certificate to 1,920 chunks of $2^{20}$ rows, about 3--6\GB of LRAT
depending on the proof (\cref{sec:eval}). This limit comes from the 31-bit BabyBear field ($p=2^{31}-2^{27}+1$), in
which LogUp counts multiplicities modulo~$p$, not from the AIR; a larger field
(e.g., the 64-bit Goldilocks field, which Plonky3 also supports) would lift
it. 

\paragraph{Testing.} We also tested the AIRs and the verifier systematically
(\cref{app:validation}) by attacks, mutations, fuzzing, and bounded SMT
testing. Every invalid trace and certificate was rejected,
every honest control was accepted, and ablations show that each range check
is necessary.

\paragraph{Mechanization.} We mechanized \cref{thm:air} for the chunk AIR in
Lean~4 with Mathlib (about 3,300 lines, part of the artifact). The model
transcribes every constraint of the chunk AIR, the formula table, the
leaf and merge circuits and the verifier's checks, with the column names of
our Rust implementation. It covers the LogUp columns, the
cryptographic fingerprint of $F$, and
Fiat-Shamir for the global challenges in the random-oracle model, with the
challenges derived from $F$ and the commitments. The final theorem states
that a cheating prover that makes $Q$ queries to the hash (the random
oracle) gets a certificate for a satisfiable $F$ accepted with probability at most $Q\cdot O(T^2)/|\Fext|$, where $T$
bounds the number of bus terms: about $Q\cdot 2^{-64}$ for 64 chunks and
$Q\cdot 2^{-54}$ at the largest size the verifier admits (1,920 chunks). The
$T^2$ comes from a union bound over pairs of bus tuples; a joint
Schwartz-Zippel argument over both LogUp challenges, which we have not
mechanized, gives about $Q\cdot 2^{-88}$. The model assumes soundness of the STARKs (including FRI)
and of the recursive verifiers, and it is a hand transcription of the Rust constraints. 

\paragraph{What the verifier trusts.} The trusted code of \tool is about
1,200 lines: the chunk and formula AIRs, the leaf circuit, the STARK
configurations, CNF parsing and fingerprinting, and the root checks. It runs
on top of the batch-STARK verifier of
Plonky3 and the circuit verifier of Plonky3-recursion, and it relies on the soundness of FRI with our parameters.
For FRI, these are $\approx$100 bits under the usual conjecture and about
58 bits under the proven analysis (\cref{app:stark}); the level of the whole
certificate is the smaller of this and the bus term above.

\section{Implementation}
\label{sec:impl}

\tool is written in Rust (about 4,200 lines, excluding Plonky3): a witness
generator (parsing and trace construction), the monolithic and
chunk AIRs with the two-phase chunk prover, the leaf and merge circuits on
Plonky3-recursion, the root verifier, and the testing harnesses of
\cref{app:validation}; \cref{app:impl} describes the components and the
command-line interface. The certificate (376--674\KB) holds the root proof,
its statement and the formula proof. The root verification key depends only
on the chunk height $h$, the leaf size $m$ and the tree depth $D$, but
not on
$F$ or $P$.

\paragraph{Frameworks and parameters.}
\tool is built on Plonky3~\cite{Plonky3} with the BabyBear field
(whose elements fit 32-bit machine words), its degree-4
extension for challenges, Poseidon2~\cite{GrassiKS23} for
Merkle trees and Fiat-Shamir (a hash designed to be cheap inside an AIR,
which keeps recursion cheap), and FRI; recursion uses
Plonky3-recursion~\cite{Plonky3rec}. The inner STARKs use FRI with blowup 2,
84 queries and 16 bits of proof-of-work, for $\approx$100 bits of conjectured
security.

\section{Evaluation}
\label{sec:eval}

We address the following questions.
\textbf{RQ1:} How does \tool compare with other ways to certify
unsatisfiability: native checking, a general-purpose zkVM and \zkprover? As the zkVM, we run a plain LRAT checker as guest code in
RISC Zero~\cite{BruestleG23}, which, like \tool, produces a succinct
proof, but does so by proving every executed
RISC-V instruction.
\textbf{RQ2:} What do the dedicated AIR, continuations and recursion each
contribute, and do they remove the memory limit while keeping the root
proof and verification time constant?
A third question, how well proving parallelizes across machines (RQ3),
is answered in \cref{app:parallel}.

\paragraph{Setup.} All experiments run on cloud virtual machines of one type, with 4
cores of an Intel Xeon processor at 2.1\,GHz and 15\GB of RAM, without a
GPU, under Ubuntu 24.04 with Rust 1.97, and with the final configuration
of \cref{sec:recursion}: one 428-byte verification key ($h=20$, $m=8$,
$D=8$) for every certificate. Times are wall-clock and come from single runs, except native checking and standalone verification (median of 3). LRAT sizes are textual file sizes.

\subsection{RQ1: Comparison with Other Approaches}
\label{sec:satcomp}

We compare \tool with native LRAT checking and with a zkVM on a random sample of SAT
Competition instances, and with \zkprover, which cannot take these
instances, on its own benchmark family.

\paragraph{Instance selection.} We draw a random sample of 400 of the
1,052 unsatisfiable instances (after removing isomorphic duplicates) of the
Main track of the SAT Competitions 2020--2025 in the Global Benchmark
Database (GBD)~\cite{IserJ24}. We run \cadical with a 5-minute limit and 5\GB of memory, and keep the
instances on which it completes with a non-trivial proof, which leaves 125
instances. Their proofs are trimmed with
\textsf{lrat-trim}~\cite{PollittFB23}, which removes learned clauses that the
refutation does not use; this needs no trust, since the AIR checks the
result. We prove all 125, from 43 families, with 1.8\KB to 4.1\GB of
LRAT before trimming and 2.4\KB to 3.8\GB after.

\begin{table}[t]
\centering
\caption{6 of the 91 certified SAT Competition instances with at least
20\MB of trimmed LRAT, end to end with recursion on 4 cores (all 118 are
in \cref{tab:satcomp-all}). LRAT: size as written by
\cadical; Trim.: size after \textsf{lrat-trim}, which is the proof that is
proved and checked; KB/s refers to it. $k$: chunks; Proof: root proof +
formula proof (KB); Verify: whole verifier process, including reading the CNF, median of 3; Mem.: peak memory; cake\_lpr, lrat-check: native
checking time of the trimmed proof (single-threaded, including file
reading).}
\label{tab:satcomp}
\setlength{\tabcolsep}{1.4pt}
\scriptsize
\resizebox{\textwidth}{!}{%
\begin{tabular}{@{}llrrrrrrrrrr@{}}
\toprule
Instance & Family & LRAT & Trim. & $k$ & Time & KB/s & Proof & Verify & Mem. & cake\_lpr & lrat-check \\
\midrule
b22 & belpyramid-puzzle & 55\MB & 22\MB & 6 & 312\,s & 69 & 327+207 & 90\,ms & 2.8\GB & 2.0\,s & 420\,ms \\
mchess16-mixed-45\ldots & mutilated-chessboard & 386\MB & 125\MB & 64 & 2,303\,s & 54 & 328+104 & 32\,ms & 7.1\GB & 12.1\,s & 2.0\,s \\
aes\_decry\_2\_round\ldots & cryptography-cbmc & 531\MB & 253\MB & 67 & 1,766\,s & 143 & 328+324 & 1,371\,ms & 13.1\GB & 46.3\,s & 3.9\,s \\
traffic\_kkb\_unknown & scheduling & 851\MB & 668\MB & 259 & 5,606\,s & 119 & 330+299 & 712\,ms & 10.4\GB & 31.1\,s & 9.8\,s \\
oddball\_24\_4\_ttf.\ldots & oddball-weighing & 1.5\GB & 1.3\GB & 513 & 3.2\,h & 107 & 329+250 & 195\,ms & 8.9\GB & 48.2\,s & 16.5\,s \\
asconhashv12\_opt6\ldots & cryptography-ascon & 4.0\GB & 3.8\GB & 1869 & 12.0\,h & 88 & 329+252 & 222\,ms & 10.8\GB & 187.5\,s & 46.7\,s \\
\bottomrule
\end{tabular}}
\end{table}

\paragraph{Results.} \emph{118 of the 125 certificates are accepted} by the
standalone verifier, and in every run a root statement with
one element changed is rejected. The other 7 runs exceed the 15\GB of
memory: their formulas have 48--484\MB, while those of the certified
instances have at most 93\MB (see Memory below).
\Cref{tab:satcomp} lists 6 of the 91 certified instances with at least 20\MB of
trimmed LRAT; \cref{app:satcomp} lists all 118. In total,
51\GB of trimmed LRAT is proved in 171 machine-hours on 4 cores
(83\KB/s). Over the 91 trimmed proofs of 20\MB or more, the
median rate is 81\KB/s (range 45--216\KB/s), and
recursion takes a median of 16\% of the time. The 31 proofs of more than
500\MB (222--1,869 chunks) take 1.4--12 hours and 7.8--13.6\GB of memory.
The largest, an Ascon hash instance (cryptography-ascon) with 3.8\GB of
trimmed LRAT (1,869 chunks, 234 leaves), takes 12 hours
(88\KB/s) and 10.8\GB of memory, and yields a
329\KB root proof that verifies in 222\,ms.

\paragraph{Certificate size, verification and memory.} The root proof is
322--331\KB on all 118 instances, while the trimmed LRAT proof
ranges from 2.4\KB to 3.8\GB. The
formula proof adds 47--347\KB. Verification time depends on the size of
$F$, which the verifier reads, parses, hashes and fingerprints, and hardly on the
proof (we time the whole verifier process, like the native checkers below,
median of 3 runs): 22--75\,ms (median 35\,ms) for the
49 formulas below 1\MB, 72--467\,ms for the 35 of 1--10\MB, and
412\,ms--2.9\,s for the 34 of 10--93\MB.
Below 1\MB of trimmed LRAT, proving takes 159--204\,s, mostly the fixed
tree. Memory is discussed in RQ2; it is dominated by the bounded phase-1
cache and the formula table, and the 7 failures are due to the latter.

\paragraph{Comparison with native checking.} On machines of the same
type we check every trimmed proof with the formally verified checker
\textsf{cake\_lpr}~\cite{TanHM21} (12\GB heap) and with \textsf{lrat-check}
from \textsf{drat-trim}~\cite{WetzlerHH14}, both single-threaded and
including file reading; all checks succeed (\cref{tab:satcomp}). From
0.6\MB of trimmed LRAT upward, verifying the \tool certificate is faster than
both checkers on 96 of the 114 instances, among them all 45 whose formula is
below 1\MB and all 73 with more than 72\MB of trimmed LRAT.
\textsf{lrat-check} is faster on the other 18, all with formulas of 1.4\MB or more: like our verifier it reads $F$, and reading
dominates when the proof is short relative to $F$. For the
67 proofs of 100\MB or more, our verifier is 21--3,899 times faster
than \textsf{cake\_lpr} and 2--1,142 times faster than \textsf{lrat-check};
for the largest proof the checkers take 187\,s and 47\,s, and our verifier
222\,ms. The verifier also receives far less data, 6,524 times less
than the trimmed LRAT proof for the largest instance.

These faster verification times come with two caveats: (1) the work moves to the prover, which on trimmed proofs of
20\MB or more takes 17--349 times as long as \textsf{cake\_lpr} and
155--1,190 times as long as lrat-check need to check the proof; and (2) \textsf{cake\_lpr} is formally verified, whereas our
verifier relies on the conjectured soundness of the STARK and of the
recursive verifiers, which our mechanization of \cref{thm:air} assumes.

\paragraph{zkVM.} The RISC Zero zkVM, running an LRAT checker as guest code, needs 9--169
RISC-V cycles per byte of LRAT on the SAT Competition proofs (median 17) and proves about 2,870 cycles per second on
this machine, i.e., about 100 bytes of LRAT per second on the proofs of more than 1\MB (12--190); its receipt is a
constant 223\KB and verifies in about 15\,ms. A real zkVM proof of 1\MB of
LRAT thus takes about three hours, and of the larger SAT Competition proofs
days to weeks. We therefore prove with the zkVM only where this takes at
most about 20 minutes (ten proofs, at 1,990--3,030 cycles/s). Elsewhere we
execute the guest, which gives the exact cycle count within seconds to
minutes, and estimate the proving time as this count divided by the median
measured rate.

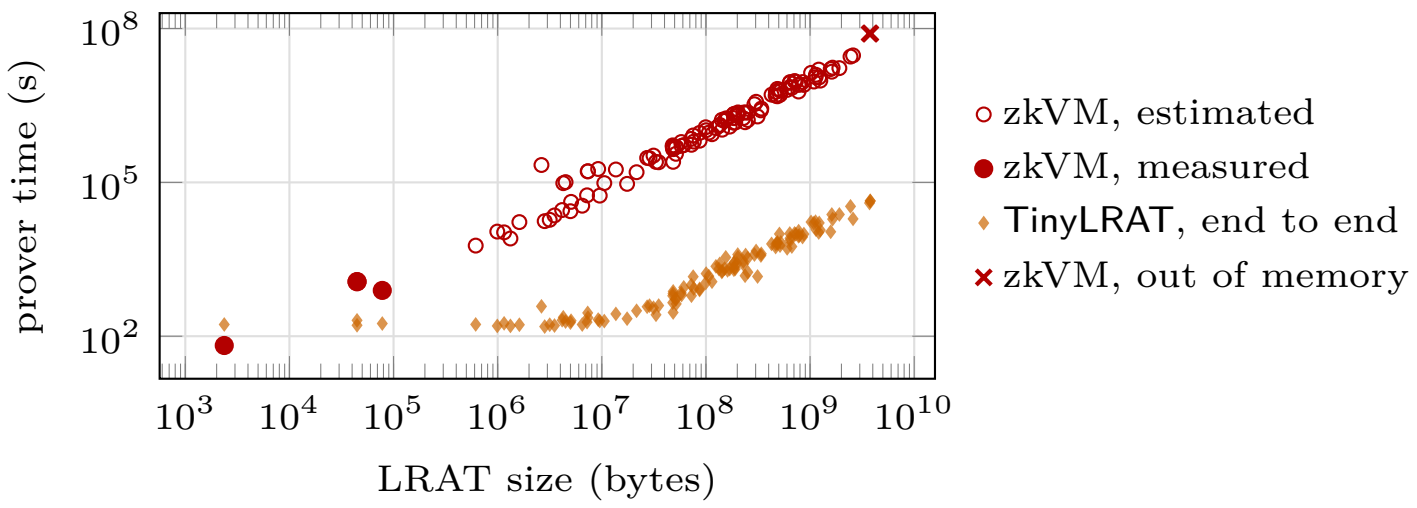
\begin{figure}[t]
\centering
\begin{tikzpicture}
\begin{loglogaxis}[width=0.55\textwidth, height=4cm,
  xlabel={LRAT size (bytes)}, ylabel={prover time (s)},
  tick label style={font=\scriptsize}, label style={font=\scriptsize},
  grid=major, grid style={gray!25}, ymax=2e8,
  legend style={at={(1.03,0.5)},anchor=west,font=\scriptsize,draw=none,cells={anchor=west}}]
\addplot[only marks,mark=o,mark size=1.3pt,red!70!black] coordinates {(615024,5848) (991018,1.097e+04) (1152744,1.06e+04) (1325379,8041) (1615311,1.681e+04) (2632426,2.182e+05) (2827677,1.754e+04) (3160619,1.864e+04) (3512505,2.266e+04) (4159318,2.888e+04) (4265258,9.65e+04) (4485971,1.012e+05) (4994773,2.741e+04) (5065956,4.167e+04) (6484282,3.509e+04) (7215875,5.592e+04) (7319169,1.641e+05) (7362039,1.648e+05) (9223336,1.824e+05) (9547451,5.519e+04) (10560777,9.686e+04) (13642117,1.784e+05) (17489700,9.357e+04) (21569342,1.579e+05) (27241134,3.001e+05) (28725562,2.953e+05) (31372685,3.33e+05) (33133716,2.507e+05) (35163460,2.467e+05) (47938588,4.956e+05) (47975732,5.267e+05) (48300819,4.445e+05) (48410567,2.515e+05) (48464845,4.748e+05) (51046063,4.858e+05) (51536428,3.608e+05) (51799698,4.902e+05) (57906892,6.122e+05) (58324060,5.157e+05) (61226288,5.337e+05) (72244259,7.047e+05) (72562778,5.41e+05) (75428146,8.217e+05) (76476575,6.243e+05) (86853339,9.211e+05) (86976415,6.495e+05) (99422346,1.188e+06) (100394365,1.04e+06) (106552188,9.328e+05) (114325839,8.692e+05) (124578017,1.14e+06) (133206371,1.264e+06) (135483248,1.325e+06) (142071795,1.657e+06) (143151588,1.066e+06) (151105734,1.582e+06) (154994524,1.766e+06) (161216469,1.76e+06) (169042497,1.223e+06) (184202643,2.133e+06) (185591006,1.453e+06) (186133491,1.789e+06) (186596849,2.165e+06) (191053918,1.468e+06) (198160007,2.157e+06) (201956947,2.013e+06) (202952695,2.314e+06) (228067053,1.788e+06) (228656998,2.294e+06) (237564375,1.489e+06) (240319001,2.32e+06) (251891281,2.29e+06) (252583311,1.644e+06) (292182826,3.344e+06) (303117841,3.73e+06) (313200152,1.928e+06) (337173493,2.536e+06) (340065654,2.749e+06) (426733587,5.139e+06) (466877080,4.906e+06) (468836147,5.827e+06) (484347827,6.647e+06) (485560979,4.774e+06) (507636570,6.451e+06) (514439194,5.094e+06) (523427797,6.106e+06) (602414703,6.371e+06) (638299357,8.707e+06) (641509544,7.254e+06) (643516974,9.047e+06) (668326882,6.992e+06) (709368641,9.476e+06) (729365633,9.175e+06) (774915262,5.914e+06) (776507253,7.988e+06) (787811164,8.125e+06) (846843596,9.044e+06) (872237096,7.951e+06) (1021988101,1.366e+07) (1088239059,9.26e+06) (1128354752,1.127e+07) (1138957409,1.254e+07) (1210876355,1.582e+07) (1223610315,1.115e+07) (1253375782,9.649e+06) (1577720975,1.622e+07) (1616940418,1.441e+07) (1645194129,1.727e+07) (1911131177,1.691e+07) (2445012135,2.841e+07) (2585586792,2.995e+07)};
\addlegendentry{zkVM, estimated}
\addplot[only marks,mark=*,mark size=1.6pt,red!70!black] coordinates {(2367,65.92) (44598,1153) (44598,1163) (77938,782.1)};
\addlegendentry{zkVM, measured}
\addplot[only marks,mark=diamond*,mark size=1.4pt,orange!80!black,fill opacity=0.7,draw opacity=0] coordinates {(2367,169.3) (44598,163.5) (44598,203.9) (77938,176.7) (615024,169.8) (991018,158.7) (1152744,178.2) (1325379,159) (1615311,167.4) (2632426,382.3) (2827677,154.2) (3160619,167.7) (3512505,161.5) (4159318,205.5) (4265258,233.7) (4485971,193.3) (4994773,184.4) (5065956,200.4) (6484282,169) (7215875,188.1) (7319169,284.8) (7362039,229.8) (9223336,210.8) (9547451,198.1) (10560777,197.3) (13642117,272.4) (17489700,219.6) (21569342,313.3) (27241134,376) (28725562,394.5) (31372685,359.2) (33133716,261.9) (35163460,396.3) (47938588,613.9) (47975732,451.2) (48300819,678.7) (48410567,290.1) (48464845,748.2) (51046063,525.8) (51536428,526.6) (51799698,427) (57906892,697.9) (58324060,636.3) (61226288,895.9) (72244259,997.5) (72562778,617.4) (75428146,1450) (76476575,852.5) (86853339,797.8) (86976415,837.7) (99422346,1093) (100394365,1663) (106552188,1486) (114325839,1157) (124578017,2306) (133206371,2050) (135483248,2566) (142071795,1794) (143151588,1868) (151105734,2075) (154994524,3449) (161216469,1923) (169042497,2041) (184202643,2595) (185591006,1980) (186133491,2695) (186596849,2223) (191053918,2057) (198160007,2617) (201956947,3915) (202952695,3470) (228067053,2548) (228656998,2878) (237564375,1512) (240319001,3836) (251891281,3332) (252583311,1773) (292182826,3915) (303117841,4595) (313200152,1460) (337173493,3747) (340065654,4048) (426733587,6314) (466877080,5485) (468836147,6271) (484347827,6479) (485560979,6744) (507636570,9867) (514439194,5840) (523427797,6720) (602414703,5168) (638299357,1.006e+04) (641509544,8133) (643516974,7386) (668326882,5611) (709368641,1.01e+04) (729365633,9755) (774915262,8912) (776507253,1.118e+04) (787811164,9244) (846843596,8599) (872237096,9814) (1021988101,1.688e+04) (1088239059,1.61e+04) (1128354752,1.713e+04) (1138957409,1.197e+04) (1210876355,1.055e+04) (1223610315,1.621e+04) (1253375782,1.171e+04) (1577720975,1.088e+04) (1616940418,2.364e+04) (1645194129,1.92e+04) (1911131177,2.368e+04) (2445012135,3.406e+04) (2585586792,1.943e+04) (3724234915,3.962e+04) (3771769136,4.36e+04) (3792456156,4.336e+04)};
\addlegendentry{\tool, end to end}
\addplot[only marks,mark=x,mark size=2pt,red!70!black,thick] coordinates {(3792456156,8e7) (3771769136,8e7) (3724234915,8e7)};
\addlegendentry{zkVM, out of memory}
\end{loglogaxis}
\end{tikzpicture}
\caption{Prover time on the 118 SAT Competition instances
(4 cores). zkVM: four real proofs, the others estimated from exact
cycle counts; $\times$: the guest runs out of its 32-bit address space.
\tool: end to end with recursion, including building the circuits.}
\label{fig:zkvm}
\end{figure}

On the 118 certified instances (\cref{fig:zkvm}), the zkVM proves the four
smallest in 66--1,163\,s; the estimates for 111 others range from 1.6 hours
to 347 days (59--347 days for the 28 of more than 500\MB), 13 years in
total. The 3 largest proofs (3.7--3.8\GB) cannot be run at all: the guest
is a 32-bit machine, and the encoded proof alone exceeds its address space.
From 1\MB of LRAT on, \tool is 51--1,540 times faster end to end; below
that, its fixed recursion tree (about two minutes, RQ2) dominates, and it is
only 4--7 times faster, or slower (on a 2.4\KB proof, 66 versus 170\,s).

\paragraph{\zkprover.} \zkprover~\cite{KeWLL25} proves binary resolution proofs, obtained by
unfolding PicoSAT traces, with one AIR row per resolution step. We 
ran both tools on the same machine with 4 threads, on eca6--eca14, the
benchmark family for which \zkprover's artifact provides inputs and on which
its authors evaluate it, using the parameters reported by its authors
(blowup 16 and 20 queries,
$\approx$80 bits; this version is not zero-knowledge). To separate the
encoding from the proof format, \tool proves two inputs: \zkprover's own
resolution proof, converted one-to-one to LRAT (each resolution step becomes
a RUP step whose hints are its two parents), and \cadical's LRAT proof of the
same formula. \Cref{tab:zkprover} shows the largest instance, eca14.

\begin{table}[t]
\centering
\caption{\tool versus \zkprover on eca14, same machine (4 cores, 15\GB).
Verification includes building the verification key from $F$.}
\label{tab:zkprover}
\setlength{\tabcolsep}{4pt}
\scriptsize
\begin{tabular}{@{}lrrr@{}}
\toprule
& \zkprover & \tool, same proof & \tool, \cadical LRAT \\
\midrule
Resolution steps & 15,445 & 15,445 & $\approx$17,100 \\
Prover time & 126\,s & 17.6\,s & 0.75\,s \\
Steps/s & 123 & 880 & 22,800 \\
Peak memory & 12.2\GB & 2.2\GB & 90\MB \\
Proof size & 557\KB & 308\KB & 221\KB \\
Verification & 4.36\,s & 53\,ms & 45\,ms \\
Security (conj.) & 80 bit & 100 bit & 100 bit \\
\bottomrule
\end{tabular}
\end{table}

On the same resolution proof, \tool is 7.2 times faster and uses 5.5 times
less memory; this isolates the encoding. In \zkprover, every row holds three
clauses padded to the maximal clause width $w$ (96 for eca14), whereas in
\tool a clause of length $L$ costs $L$ narrow rows. Proving
\cadical's LRAT proof instead (prover time only; generating either proof is not
included), \tool is 168 times faster and uses 135 times
less memory, because RUP steps are not unfolded into binary resolution.
Verification is about 80 times faster, plausibly because \zkprover's tables
have hundreds of columns that are opened at every query. At \zkprover's
cheapest admissible setting (blowup 8), the two speedups are 3.8 and 90
times. \zkprover's time is nearly flat (118--129\,s) from eca6 to eca14, so
the smaller instances give larger speedups (up to 28 and 577 times).
\Cref{app:impl} compares the zero-knowledge versions.

In summary, \tool certifies 118 of the 125 sampled SAT Competition
proofs, up to 3.8\GB of LRAT, with a certificate of constant size that
verifies faster than native checking on 96 of 114 instances, and proves
orders of magnitude faster than both a general-purpose zkVM and \zkprover.

\subsection{RQ2: From a Dedicated AIR to Recursion}
\label{sec:ablation}

RQ2 uses the 118 certified SAT Competition proofs of RQ1;
\cref{app:rq3all} repeats the analysis on crafted pigeonhole and random
3-CNF formulas, with proofs of up to 3.1\GB.

\paragraph{Dedicated AIR versus zkVM.} On the 31 SAT Competition proofs on
which it fits in memory (up to 48\MB), the monolithic AIR is 930--3,500
times faster than the zkVM and proves 100--660\KB of LRAT per second
from 1\MB on; \cref{tab:air-vs-zkvm} in \cref{app:zkvm} shows the same on
crafted proofs. Each hint literal costs one narrow row instead of about 90
cycles. The price is that the monolithic proof is no longer of constant size
(96--410\KB, growing as $O(\log^2 N)$) and that memory grows with both the
proof and the formula: the monolithic AIR exceeds 15\GB on 87 of the 118
proofs, from 2.6\MB of LRAT on (with a 63\MB formula), and on all of more
than 48\MB. Both are addressed by chunking and recursion.

\begin{figure}[t]
\centering
\begin{tikzpicture}
\begin{groupplot}[group style={group size=3 by 1,horizontal sep=1.05cm},
  width=0.365\textwidth, height=3.6cm, xmode=log, xmin=1e3, xmax=8e9,
  xtick={1e4,1e6,1e8}, xlabel={trimmed LRAT size (bytes)},
  tick label style={font=\scriptsize}, label style={font=\scriptsize},
  ylabel shift=-3pt, grid=major, grid style={gray!25},
  legend style={font=\scriptsize,draw=none,legend columns=3,cells={anchor=west},
    /tikz/every even column/.append style={column sep=6pt}}]
\nextgroupplot[ylabel={peak memory (GB)},ymode=log,ymin=0.004,ymax=200,legend to name=rqthreelegend]
\addplot[only marks,mark=square*,mark size=1.1pt,blue!70!black,fill opacity=0.7,draw opacity=0] coordinates {(2367,0.013) (44598,0.045) (44598,0.045) (77938,0.075) (615024,0.594) (991018,0.33) (1152744,1.11) (1325379,0.579) (1615311,0.675) (2827677,1.11) (3160619,1.14) (3512505,1.15) (4159318,1.25) (4265258,4.33) (4485971,4.32) (4994773,1.25) (5065956,4.26) (6484282,1.25) (7215875,2.49) (7319169,7.92) (7362039,7.91) (9223336,8.6) (9547451,4.33) (10560777,2.89) (13642117,8.62) (17489700,2.46) (21569342,8.65) (27241134,11.2) (31372685,11.2) (33133716,10.6) (48410567,9.62)};
\addplot[only marks,mark=diamond*,mark size=1.4pt,orange!80!black,fill opacity=0.7,draw opacity=0] coordinates {(2367,2.58) (44598,2.63) (44598,2.6) (77938,2.59) (615024,2.62) (991018,2.62) (1152744,2.59) (1325379,2.6) (1615311,2.6) (2632426,13.4) (2827677,2.62) (3160619,2.6) (3512505,2.61) (4159318,2.63) (4265258,3.69) (4485971,3.69) (4994773,2.62) (5065956,2.6) (6484282,2.64) (7215875,2.67) (7319169,7.04) (7362039,7.04) (9223336,7.06) (9547451,2.65) (10560777,2.66) (13642117,7.06) (17489700,2.62) (21569342,2.83) (27241134,8.86) (28725562,4.62) (31372685,9.17) (33133716,5.52) (35163460,4.62) (47938588,7.01) (47975732,13.6) (48300819,7.01) (48410567,3.6) (48464845,7.01) (51046063,11.3) (51536428,6.43) (51799698,10.1) (57906892,12.8) (58324060,7.04) (61226288,7.04) (72244259,13.5) (72562778,6.87) (75428146,7.07) (76476575,7.06) (86853339,12.8) (86976415,7.77) (99422346,7.09) (100394365,7.09) (106552188,7.11) (114325839,9.49) (124578017,7.13) (133206371,7.2) (135483248,7.15) (142071795,7.88) (143151588,7.86) (151105734,7.19) (154994524,7.22) (161216469,7.22) (169042497,7.89) (184202643,7.28) (185591006,9.6) (186133491,7.3) (186596849,7.9) (191053918,7.26) (198160007,7.29) (201956947,7.26) (202952695,7.32) (228067053,9.65) (228656998,7.36) (237564375,13.1) (240319001,7.41) (251891281,7.34) (252583311,13.1) (292182826,7.45) (303117841,7.49) (313200152,9.87) (337173493,9.81) (340065654,7.49) (426733587,7.69) (466877080,7.69) (468836147,7.74) (484347827,8.44) (485560979,7.9) (507636570,7.86) (514439194,7.86) (523427797,7.77) (602414703,13.6) (638299357,8.12) (641509544,8.02) (643516974,8.02) (668326882,10.4) (709368641,8.27) (729365633,8.2) (774915262,8.81) (776507253,8.1) (787811164,10.7) (846843596,7.94) (872237096,8.74) (1021988101,8.69) (1088239059,9.21) (1128354752,9.09) (1138957409,8.33) (1210876355,9.46) (1223610315,8.97) (1253375782,8.88) (1577720975,9.14) (1616940418,10) (1645194129,10.5) (1911131177,10.5) (2445012135,11.2) (2585586792,10.5) (3724234915,10.4) (3771769136,10.1) (3792456156,10.8)};
\addplot[only marks,mark=x,mark size=1.6pt,blue!60] coordinates {(2632426,30) (28725562,30) (35163460,30) (47938588,30) (47975732,30) (48300819,30) (48464845,30) (51046063,30) (51536428,30) (51799698,30) (57906892,30) (58324060,30) (61226288,30) (72244259,30) (72562778,30) (75428146,30) (76476575,30) (86853339,30) (86976415,30) (99422346,30) (100394365,30) (106552188,30) (114325839,30) (124578017,30) (133206371,30) (135483248,30) (142071795,30) (143151588,30) (151105734,30) (154994524,30) (161216469,30) (169042497,30) (184202643,30) (185591006,30) (186133491,30) (186596849,30) (191053918,30) (198160007,30) (201956947,30) (202952695,30) (228067053,30) (228656998,30) (237564375,30) (240319001,30) (251891281,30) (252583311,30) (292182826,30) (303117841,30) (313200152,30) (337173493,30) (340065654,30) (426733587,30) (466877080,30) (468836147,30) (484347827,30) (485560979,30) (507636570,30) (514439194,30) (523427797,30) (602414703,30) (638299357,30) (641509544,30) (643516974,30) (668326882,30) (709368641,30) (729365633,30) (774915262,30) (776507253,30) (787811164,30) (846843596,30) (872237096,30) (1021988101,30) (1088239059,30) (1128354752,30) (1138957409,30) (1210876355,30) (1223610315,30) (1253375782,30) (1577720975,30) (1616940418,30) (1645194129,30) (1911131177,30) (2445012135,30) (2585586792,30) (3724234915,30) (3771769136,30) (3792456156,30)};
\addlegendentry{monolithic AIR}
\addlegendentry{chunked + recursion}
\addlegendentry{monolithic: out of memory}
\addplot[dashed,gray,domain=1e3:8e9,samples=2,forget plot] {15};
\node[font=\tiny,gray,anchor=south west] at (axis cs:1.5e3,15) {15\,GB machine};
\nextgroupplot[ylabel={certificate (KB)},ymode=normal,ymin=0,ymax=750]
\addplot[only marks,mark=square*,mark size=1.1pt,blue!70!black,fill opacity=0.7,draw opacity=0] coordinates {(2367,95.76) (44598,203.6) (44598,200.6) (77938,214.6) (615024,270.8) (991018,275.6) (1152744,281.2) (1325379,282) (1615311,297.6) (2827677,304.3) (3160619,310) (3512505,303.8) (4159318,309.3) (4265258,363.9) (4485971,367.8) (4994773,305) (5065956,337.9) (6484282,310.7) (7215875,334.8) (7319169,378.3) (7362039,380.9) (9223336,395.3) (9547451,348.8) (10560777,327.9) (13642117,397.5) (17489700,337.8) (21569342,380.2) (27241134,377.4) (31372685,384.1) (33133716,409.6) (48410567,389.6)};
\addplot[only marks,mark=diamond*,mark size=1.4pt,orange!80!black,fill opacity=0.7,draw opacity=0] coordinates {(2367,375.6) (44598,486.3) (44598,479.4) (77938,431.3) (615024,491) (991018,539.7) (1152744,414.6) (1325379,480.1) (1615311,534.2) (2632426,673.9) (2827677,494.3) (3160619,494.9) (3512505,495.8) (4159318,540.1) (4265258,627.3) (4485971,623.6) (4994773,539.9) (5065956,456.4) (6484282,537.6) (7215875,547.4) (7319169,643.6) (7362039,643.2) (9223336,647.5) (9547451,512.7) (10560777,598.2) (13642117,652.4) (17489700,559) (21569342,533.7) (27241134,648.9) (28725562,562.6) (31372685,650.7) (33133716,624) (35163460,575.8) (47938588,492) (47975732,673.5) (48300819,493.6) (48410567,595.7) (48464845,495.2) (51046063,644.3) (51536428,557.8) (51799698,647.6) (57906892,647.1) (58324060,558.2) (61226288,516.8) (72244259,671.6) (72562778,601.2) (75428146,430.8) (76476575,554.7) (86853339,649.4) (86976415,602.8) (99422346,539.5) (100394365,427.1) (106552188,496.8) (114325839,622.8) (124578017,433) (133206371,517.5) (135483248,431.3) (142071795,600.9) (143151588,601.9) (151105734,479.5) (154994524,430.6) (161216469,537.3) (169042497,601.4) (184202643,446.9) (185591006,628.6) (186133491,515.2) (186596849,596.8) (191053918,557.3) (198160007,514.8) (201956947,434.2) (202952695,445.5) (228067053,622) (228656998,497.3) (237564375,650) (240319001,512.6) (251891281,549.3) (252583311,652.8) (292182826,537) (303117841,494.4) (313200152,621.5) (337173493,623) (340065654,574.7) (426733587,476.8) (466877080,573.2) (468836147,497.9) (484347827,605.5) (485560979,509.4) (507636570,429.3) (514439194,555.2) (523427797,577.4) (602414703,649.6) (638299357,459.7) (641509544,456) (643516974,573.4) (668326882,629.4) (709368641,495.9) (729365633,480.2) (774915262,604) (776507253,652.2) (787811164,623.7) (846843596,646.6) (872237096,462.5) (1021988101,480.7) (1088239059,428.7) (1128354752,414.4) (1138957409,647.7) (1210876355,609.4) (1223610315,496.9) (1253375782,578.8) (1577720975,579.6) (1616940418,479.9) (1645194129,602.4) (1911131177,554.2) (2445012135,477) (2585586792,575.6) (3724234915,577.6) (3771769136,577.8) (3792456156,581.4)};
\addplot[only marks,mark=x,mark size=1.6pt,blue!60] coordinates {(2632426,720) (28725562,720) (35163460,720) (47938588,720) (47975732,720) (48300819,720) (48464845,720) (51046063,720) (51536428,720) (51799698,720) (57906892,720) (58324060,720) (61226288,720) (72244259,720) (72562778,720) (75428146,720) (76476575,720) (86853339,720) (86976415,720) (99422346,720) (100394365,720) (106552188,720) (114325839,720) (124578017,720) (133206371,720) (135483248,720) (142071795,720) (143151588,720) (151105734,720) (154994524,720) (161216469,720) (169042497,720) (184202643,720) (185591006,720) (186133491,720) (186596849,720) (191053918,720) (198160007,720) (201956947,720) (202952695,720) (228067053,720) (228656998,720) (237564375,720) (240319001,720) (251891281,720) (252583311,720) (292182826,720) (303117841,720) (313200152,720) (337173493,720) (340065654,720) (426733587,720) (466877080,720) (468836147,720) (484347827,720) (485560979,720) (507636570,720) (514439194,720) (523427797,720) (602414703,720) (638299357,720) (641509544,720) (643516974,720) (668326882,720) (709368641,720) (729365633,720) (774915262,720) (776507253,720) (787811164,720) (846843596,720) (872237096,720) (1021988101,720) (1088239059,720) (1128354752,720) (1138957409,720) (1210876355,720) (1223610315,720) (1253375782,720) (1577720975,720) (1616940418,720) (1645194129,720) (1911131177,720) (2445012135,720) (2585586792,720) (3724234915,720) (3771769136,720) (3792456156,720)};
\nextgroupplot[ylabel={verification (ms)},ymode=log,ymin=1,ymax=8000]
\addplot[only marks,mark=square*,mark size=1.1pt,blue!70!black,fill opacity=0.7,draw opacity=0] coordinates {(2367,4.3) (44598,11.7) (44598,11.4) (77938,12.5) (615024,14.3) (991018,12.3) (1152744,15.8) (1325379,13.4) (1615311,20.3) (2827677,18.5) (3160619,13.8) (3512505,13.3) (4159318,16) (4265258,20.4) (4485971,19.8) (4994773,12.8) (5065956,15.4) (6484282,17.4) (7215875,17.8) (7319169,17) (7362039,17) (9223336,18.5) (9547451,21.2) (10560777,19.6) (13642117,17.7) (17489700,20.1) (21569342,16.1) (27241134,23.7) (31372685,24.9) (33133716,22) (48410567,26.2)};
\addplot[only marks,mark=diamond*,mark size=1.4pt,orange!80!black,fill opacity=0.7,draw opacity=0] coordinates {(2367,22) (44598,33.6) (44598,34.3) (77938,30.2) (615024,36.4) (991018,72.4) (1152744,23.8) (1325379,31.4) (1615311,104) (2632426,2.49e+03) (2827677,41.6) (3160619,59.8) (3512505,40.5) (4159318,104) (4265258,771) (4485971,725) (4994773,102) (5065956,25.9) (6484282,94) (7215875,152) (7319169,1.32e+03) (7362039,1.27e+03) (9223336,1.37e+03) (9547451,46.7) (10560777,413) (13642117,1.54e+03) (17489700,133) (21569342,89.9) (27241134,1.49e+03) (28725562,136) (31372685,1.51e+03) (33133716,707) (35163460,209) (47938588,42.4) (47975732,2.88e+03) (48300819,40.5) (48410567,431) (48464845,39.4) (51046063,1.42e+03) (51536428,121) (51799698,1.38e+03) (57906892,1.43e+03) (58324060,171) (61226288,47) (72244259,2.74e+03) (72562778,466) (75428146,23.8) (76476575,129) (86853339,1.48e+03) (86976415,412) (99422346,72.2) (100394365,26.8) (106552188,53.3) (114325839,791) (124578017,31.6) (133206371,47.6) (135483248,36.3) (142071795,379) (143151588,406) (151105734,32.3) (154994524,26.2) (161216469,72.1) (169042497,434) (184202643,25.5) (185591006,748) (186133491,50.8) (186596849,467) (191053918,111) (198160007,52) (201956947,24.2) (202952695,26.1) (228067053,720) (228656998,47.2) (237564375,1.3e+03) (240319001,51.3) (251891281,136) (252583311,1.37e+03) (292182826,74.9) (303117841,47.6) (313200152,854) (337173493,724) (340065654,199) (426733587,31.7) (466877080,214) (468836147,40.4) (484347827,382) (485560979,47.1) (507636570,25.2) (514439194,111) (523427797,195) (602414703,1.34e+03) (638299357,29.2) (641509544,28.9) (643516974,229) (668326882,712) (709368641,38.5) (729365633,39.1) (774915262,447) (776507253,1.19e+03) (787811164,630) (846843596,1.53e+03) (872237096,28.6) (1021988101,34.9) (1088239059,25.1) (1128354752,22.6) (1138957409,1.48e+03) (1210876355,380) (1223610315,36.9) (1253375782,195) (1577720975,214) (1616940418,32.3) (1645194129,327) (1911131177,115) (2445012135,32.3) (2585586792,233) (3724234915,212) (3771769136,227) (3792456156,222)};
\addplot[only marks,mark=x,mark size=1.6pt,blue!60] coordinates {(2632426,6000) (28725562,6000) (35163460,6000) (47938588,6000) (47975732,6000) (48300819,6000) (48464845,6000) (51046063,6000) (51536428,6000) (51799698,6000) (57906892,6000) (58324060,6000) (61226288,6000) (72244259,6000) (72562778,6000) (75428146,6000) (76476575,6000) (86853339,6000) (86976415,6000) (99422346,6000) (100394365,6000) (106552188,6000) (114325839,6000) (124578017,6000) (133206371,6000) (135483248,6000) (142071795,6000) (143151588,6000) (151105734,6000) (154994524,6000) (161216469,6000) (169042497,6000) (184202643,6000) (185591006,6000) (186133491,6000) (186596849,6000) (191053918,6000) (198160007,6000) (201956947,6000) (202952695,6000) (228067053,6000) (228656998,6000) (237564375,6000) (240319001,6000) (251891281,6000) (252583311,6000) (292182826,6000) (303117841,6000) (313200152,6000) (337173493,6000) (340065654,6000) (426733587,6000) (466877080,6000) (468836147,6000) (484347827,6000) (485560979,6000) (507636570,6000) (514439194,6000) (523427797,6000) (602414703,6000) (638299357,6000) (641509544,6000) (643516974,6000) (668326882,6000) (709368641,6000) (729365633,6000) (774915262,6000) (776507253,6000) (787811164,6000) (846843596,6000) (872237096,6000) (1021988101,6000) (1088239059,6000) (1128354752,6000) (1138957409,6000) (1210876355,6000) (1223610315,6000) (1253375782,6000) (1577720975,6000) (1616940418,6000) (1645194129,6000) (1911131177,6000) (2445012135,6000) (2585586792,6000) (3724234915,6000) (3771769136,6000) (3792456156,6000)};
\end{groupplot}
\end{tikzpicture}\\[1pt]
\ref*{rqthreelegend}
\caption{Monolithic AIR versus chunking with recursion on the 118 certified
SAT Competition proofs, by trimmed LRAT size: peak prover memory,
certificate size (with recursion: root proof and formula proof) and
standalone verification time. The monolithic AIR proves 31 of them, up to
48\MB, and runs out of memory on the other 87 ($\times$, at the top of each
panel), from 2.6\MB on, since its memory also grows with the formula.
Verification includes the pass over the formula (up to 93\MB of CNF), which
dominates its time (RQ1). \Cref{fig:rq3-crafted} in \cref{app:rq3all} shows
the same on crafted formulas. The dashed line is the memory of the machine.}
\label{fig:rq3}
\end{figure}
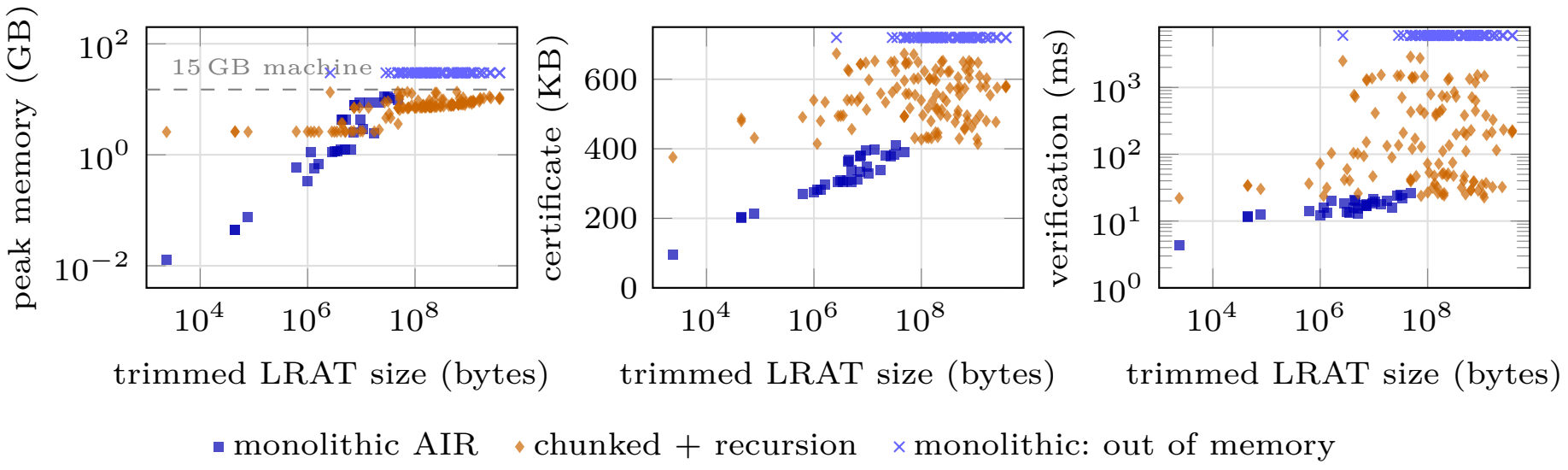

\paragraph{Continuations and recursion.} \Cref{tab:recursion} shows end-to-end runs with recursion on selected
instances; \cref{tab:chunked} in \cref{app:rq3all} shows chunk proving alone, without
recursion, on crafted formulas. Prover time grows linearly with the size of the
proof in every configuration; \cref{fig:rq3} compares what recursion changes
with respect to the monolithic AIR: memory, certificate size and verification
time.

\begin{table}[t]
\centering
\caption{End to end with recursion, on selected SAT Competition instances
(\cref{tab:satcomp-all} in \cref{app:satcomp} lists all of them, together
with the monolithic AIR on the same proofs), with one verification key (428 bytes)
for all rows: chunks of $2^{20}$ rows, 8 chunks per leaf, depth 8. $k$:
number of chunks; Chunks: chunk proving time; Leaves: total time (real
leaves + one identity leaf, a leaf with no chunks that pads the
fixed-depth tree, \cref{sec:recursion}); Merges: total time of the merge
proofs, the inner tree nodes that each verify two child proofs (number);
Total: Chunks + Leaves + Merges, plus building the circuits ($\approx$20\,s)
and parsing. Verification is standalone (CNF,
certificate, key file) and includes reading and parsing the CNF, the formula proof (164--318\KB) and the
fingerprint of $F$.}
\label{tab:recursion}
\setlength{\tabcolsep}{2.2pt}
\setlength{\aboverulesep}{0pt}\setlength{\belowrulesep}{0pt}
\renewcommand{\arraystretch}{1.25}
\scriptsize
\resizebox{\textwidth}{!}{%
\begin{tabular}{@{}lr|rrrrrrr|rr@{}}
\toprule
\multicolumn{2}{@{}c|}{Input} & \multicolumn{7}{c|}{Prover} & \multicolumn{2}{c@{}}{Verifier} \\
Instance & Trim. & $k$ & Chunks & Leaves & Merges & Total & KB/s & Mem. & Cert. & Verify \\
\midrule
pbl-00070\ldots & 615\KB & 1 & 17\,s & 40\,s (1+1) & 92\,s (15) & 170\,s & 4 & 2.6\GB & 491\KB & 36\,ms \\
hwmcc10\ldots & 7.2\MB & 2 & 39\,s & 40\,s (1+1) & 90\,s (15) & 188\,s & 38 & 2.7\GB & 547\KB & 152\,ms \\
9vliw\_bp\_mc & 29\MB & 12 & 229\,s & 58\,s (2+1) & 87\,s (15) & 393\,s & 73 & 4.6\GB & 563\KB & 136\,ms \\
satch2ways12u & 61\MB & 31 & 681\,s & 96\,s (4+1) & 97\,s (16) & 894\,s & 68 & 7.0\GB & 517\KB & 47\,ms \\
sqrt-mitern172 & 303\MB & 171 & 3,894\,s & 474\,s (22+1) & 196\,s (33) & 4,586\,s & 66 & 7.5\GB & 494\KB & 48\,ms \\
w19-8.0 & 1.1\GB & 448 & 2.9\,h & 1,116\,s (56+1) & 362\,s (65) & 3.3\,h & 95 & 8.3\GB & 648\KB & 1,480\,ms \\
grs-64-64 & 2.6\GB & 808 & 4.6\,h & 2,180\,s (101+1) & 661\,s (112) & 5.4\,h & 133 & 10.5\GB & 576\KB & 233\,ms \\
\bottomrule
\end{tabular}}
\end{table}

\paragraph{Memory.} With chunking, memory depends mainly on the chunk size and
the formula, and grows only slowly with the length of the proof: for
formulas below 10\MB, peak memory is 7.0--7.9\GB at 20--100 chunks and
8.7--11.2\GB at 500--1,869 chunks, mostly the bounded cache of phase-1
prover data (\cref{sec:chunks}); without it, memory is about 2\GB at a
cost of 13\% in chunk proving time. The prover also holds the formula
table, which brings it to 13.6\GB on the largest certified formulas, and
the 7 failures of RQ1 have formulas of 48--484\MB; chunking the formula
table would remove this limit.

\paragraph{Constant root.} Certificates are 376--674\KB, with root proofs of
322--331\KB, and verify with the same 428-byte key, from 2.4\KB to
3.8\GB of trimmed LRAT (\cref{fig:rq3}); verification time depends on the
formula rather than on the proof. The 16 proofs of more than 1\GB
(448--1,869 chunks) take 2.9--12 hours (61--145\KB/s) and at most
11.2\GB.

\paragraph{The price of recursion.} Recursion (leaves and merges) takes a
median of 16\% of the end-to-end time on the proofs of 20\MB or more; the
fixed tree costs about two minutes (117--168\,s with up to 8 chunks)
regardless of $k$, which dominates only for small proofs. End to end, \tool
proves 45--216\KB of LRAT per second on 4 cores from 20\MB on (median
81\KB/s), several hundred times the rate of the zkVM. The remaining time is
almost entirely chunk proving, where phase~2 (15--23\,s per $2^{20}$-row
chunk) appears to be dominated by computing the quotient polynomial on the
low-degree extension (details in \cref{app:stark}).

In summary, the dedicated AIR accounts for the speedup over the zkVM,
while chunking and recursion remove the memory limit of the monolithic AIR
and keep the root proof constant, at a cost of about 16\% of the proving
time.

\section{Related Work}
\label{sec:related}

\paragraph{Interactive proofs for UNSAT.}
Czerner, Esparza, Krasotin and Krauss~\cite{CzernerEKK24,CzernerEKK26} give
an interactive, information-theoretically sound proof system for UNSAT based
on Davis-Putnam resolution, with a verifier polynomial in the formula; they
list CDCL and LRAT as open problems, which we address with a non-interactive
argument. Their soundness is statistical and needs no cryptographic assumptions,
but their proofs are interactive
and follow Davis-Putnam refutations, which can be exponentially longer than
CDCL proofs; ours is transferable and follows the solver's own proof, at the
price of computational soundness.

\paragraph{Zero-knowledge proofs of proofs.}
\zkunsat~\cite{LuoAHPTW22} proves in zero knowledge that a committed formula
has a resolution refutation, with designated-verifier VOLE protocols whose
communication is linear in the proof; Karthikeyan et
al.~\cite{KarthikeyanKMH26} reduce its memory by normalizing LRAT chains,
and the approach extends to QBF~\cite{KarthikeyanLML26}, SMT
(ZKSMT~\cite{LuickKAHPPTWL24}) and Lean proof terms (zkPi~\cite{LauferOB24}).
These systems target zero knowledge, not succinct, publicly verifiable certificates.
\zkprover~\cite{KeWLL25} is closest (\cref{sec:eval}): a zero-knowledge
Plonky3 AIR with Coq-verified constraints for binary resolution, without
LRAT, recursion or continuations.

\paragraph{Proof checking.}
Verified LRAT checkers~\cite{Cruz-FilipeHHKS17,Lammich20,TanHM21} and
\textsf{drat-trim}~\cite{WetzlerHH14} make UNSAT results trustworthy, but
checking is linear in the proof and requires it. Distributed solvers can combine proofs~\cite{MichaelsonSHKW23} or
check them on the fly without storing them~\cite{Schreiber24}, which requires
trusting whoever ran the checker; this is the trust that \tool removes.
zkVMs such as RISC Zero~\cite{BruestleG23} and SP1~\cite{SP1} run an
existing checker unmodified, but three orders of magnitude slower (RQ1).
\section{Conclusion}
\label{sec:conclusion}

We have shown that checking an LRAT proof of unsatisfiability can be delegated
without trusting the party that checks it. A solver's LRAT proof of up to several gigabytes becomes a certificate of a few hundred kilobytes that anyone can verify
in milliseconds, plus one pass over the formula, without ever seeing the
proof. The key is an AIR that checks RUP steps directly, with one narrow row
per literal that the checker reads, so that proving cost follows the size of
the proof rather than the instructions of a checker run in a zkVM; chunking
and recursion then remove the memory limit and keep the certificate constant. This is practical at competition
scale: \tool certifies sampled SAT Competition proofs of up to 3.8\GB,
orders of magnitude faster than a general-purpose zkVM, and its certificates
are usually verified faster than the proofs can be checked natively.

Several directions remain open. A zero-knowledge chunked prover, for
confidential formulas, needs randomized phase-1 commitments and the bus check
inside the recursion. A pairing-based SNARK~\cite{Groth16} wrapper would
shrink certificates to a few hundred bytes. Other directions are cube-and-conquer,
GPU proving, and deriving the Lean model of \cref{thm:air} from the code.

\begin{credits}
\subsubsection{\ackname} This research was supported by a grant from the
Israeli Science Foundation (grant number 558/24).
\end{credits}

\bibliographystyle{splncs04}
\bibliography{refs}
\newpage

\appendix
\section{Proof of Theorem~\ref{thm:air}}
\label{app:proof}

We prove \cref{thm:air} for the chunked AIR; the monolithic AIR is the
special case $k=1$ in which the formula table is preprocessed. We write
$\mathit{rows}$ for the total number of rows of all chunks, $k\cdot 2^h$.

\paragraph{The cryptographic layer.} We assume that the batch STARKs, the
recursive verifiers and the Fiat-Shamir hash chain are sound, so that the
committed tables satisfy all transition constraints, and that LogUp is sound
for the global challenges: a balanced bus implies, except with negligible
probability, that for every tuple value $v$
\begin{equation}
\textstyle\sum_{\text{rows that send } v} m \;-\; \#\{\text{rows that receive } v\}\;\equiv\;0 \pmod p.
\label{eq:logup}
\end{equation}
Tuples are fingerprinted with powers of a random $\beta$ in $\Fext$ and the
buses are separated by tags, so tuple collisions are negligible as well. In
the chunked version, the formula table is committed by the prover; the
verifier's Horner fingerprint of $F$ at the random $\gamma$, derived from a
digest of $F$ and after the commitment, equals the fingerprint of the committed columns
$(\mathit{id},\mathit{pos},\mathit{lit},\mathit{last},\mathit{active})$, so by
Schwartz-Zippel these columns are those of $F$. Only active rows may have a
nonzero multiplicity.

\paragraph{Checks made by the verifier.} Besides the bus sums, contiguity
and $\mathit{done}=1$, the root verifier checks
(a) $k\cdot 2^h<p$,
(b) $V<(p-1)/2$ for the number of variables $V$ of $F$, and
(c) $n+1\le s_{\mathrm{fin}}$ and $s_{\mathrm{fin}}-(n+1)\le p-2^{30}$ for the
final step counter $s_{\mathrm{fin}}$, i.e., step identifiers do not wrap
around and there are at most $p-2^{30}$ steps.
These side conditions of \cref{thm:air} are thus not assumptions about the
prover: the verifier rejects any certificate that violates them. Without
check~(a), a prover could ``receive'' a clause that was never written $p$
times and balance the bus; with chunks of $2^{20}$ rows this needs about
1,900 chunks, which is within reach.

\paragraph{Lemma 1 (received tuples were sent).} \emph{Every tuple received on
a bus equals the tuple of some row that sends it with a nonzero multiplicity.}
Each row receives at most one tuple per term, so a tuple value $v$ is received
at least once and at most $\mathit{rows}<p$ times by (a) (for the local
buses, at most $6\cdot 2^h<p$ times per chunk, since a row has at most six
receiving terms). If no row sends $v$ with a nonzero
multiplicity, \eqref{eq:logup} says that this number is $0$ modulo $p$, a
contradiction. Senders are restricted by the constraints: on \bus{CL}, only
active formula rows and \textsc{lit} rows; on \bus{FL}, only \textsc{lit} rows
and unit rows; on \bus{RG}, the row counter, whose values are $0,\dots,2^h-1$.
Hence every value received on \bus{RG} is an integer in $[0,2^h)$.

\paragraph{Literals.} Literals are elements of $L=\Fp\setminus\{0\}$, and
negation is field negation, a fixed-point-free involution on $L$. A
\emph{generalized assignment} is a map $\tau:L\to\{0,1\}$ with
$\tau(-x)=1-\tau(x)$. By (b), the literals of $F$ embed injectively into $L$
and negation commutes with the embedding, so $F$ is satisfiable if and only if
some generalized assignment satisfies it (extend an assignment arbitrarily to
the other pairs $\{x,-x\}$, or restrict one). Derived literals are nonzero
because of the inverse column, so every clause written to \bus{CL} is a set of
elements of $L$. Values of $L$ that are not literals of $F$ thus behave like
fresh variables.

\paragraph{Steps.} The transition constraints split the rows of each chunk
into maximal blocks with the same step identifier $s$, followed by padding.
A block consists of \textsc{lit} rows at positions $0,1,\dots$ ending with
$\mathit{last}=1$, then hint groups. A hint group is a maximal run of
\textsc{hint} rows with the same hint identifier $h$, positions $0,1,\dots$,
ending at the first row with $\mathit{last}=1$; $g$ denotes its first row and
the column \textsc{gs} equals $g$ on every row of the group. At most one row
of a group is a unit row, a block ends exactly at a group without a unit (the
conflict), and only a conflict can be followed by padding or by a new block,
whose identifier is $s+1$. In the chunked version, $s_{\mathrm{next}}$ of each
chunk is the identifier after its last block, the verifier and the leaf
circuits check $s_{\mathrm{first}}^{(j+1)}=s_{\mathrm{next}}^{(j)}$ and
$s_{\mathrm{first}}^{(1)}=n+1$. So the blocks of all chunks carry the
identifiers $n+1,\dots,s_{\mathrm{fin}}-1$, each exactly once, and by (c)
these are distinct integers in $[n+1,p)$. Let $D_s$ be the set of literals of
the \textsc{lit} rows of block $s$ (empty if it has none), and $C_c$ the
clauses of $F$ for $c\le n$.

\paragraph{Lemma 2 (clause reads).} \emph{Every hint group of block $s$
reads a complete clause $E\in\{C_1,\dots,C_n,D_{n+1},\dots,D_{s-1}\}$: its
literals are exactly the literals of $E$.} By Lemma~1, the tuple
$(h,\mathit{pos},\mathit{lit},\mathit{last})$ of every row of the group was
sent by an active formula row or by a \textsc{lit} row. A \textsc{lit} row of
block $s'$ sends identifier $s'$, and formula rows send identifiers
$1,\dots,n$; since all these identifiers are distinct, there is exactly one
writer $w$ of identifier $h$ (the formula, or block $s'=h$), and for each
position at most one tuple, whose $\mathit{last}$ flag is $1$ exactly at the
writer's last position. The group reads positions $0,1,\dots$ and stops at the
first $\mathit{last}=1$, so it reads the writer's clause completely. Finally
$w<s$: the range check gives $s-h-1\equiv v\pmod p$ with
$v=d_{\mathrm{lo}}+2^{16}d_{\mathrm{hi}}\in[0,2^{30})$. Indeed, $d_{\mathrm{lo}}$,
$d_{\mathrm{lo}}+H$, $d_{\mathrm{hi}}$ and $d_{\mathrm{hi}}+H+2^{16}-2^{14}$ are
all received on \bus{RG}, where $H=2^h-2^{16}$ is a column that the AIR fixes
to this constant; values in $[0,2^h)$ with this shift force
$d_{\mathrm{lo}}<2^{16}$ and $d_{\mathrm{hi}}<2^{14}$ for every $h\ge 16$. Both $s$ and $h$ are
integers in $[1,s_{\mathrm{fin}})$. If $h\ge s$, then
$v=p+s-1-h\ge p-(s_{\mathrm{fin}}-(n+1))\ge 2^{30}$ by (c), a contradiction.
Hence $h<s$.

\paragraph{Lemma 3 (propagation).} \emph{Let $\tau$ be a generalized
assignment that satisfies $F$ and $D_{n+1},\dots,D_{s-1}$. Then $\tau$
satisfies $D_s$.} Suppose not, so $\tau(\ell)=0$ for all $\ell\in D_s$. We
show by induction on $r$ that for every row $r$ of block $s$ that sends on
\bus{FL} (a \textsc{lit} row, with $x=\mathit{lit}$, or a unit row, with
$x=-\mathit{lit}$), $\tau(x)=0$. For \textsc{lit} rows this holds by
assumption. Let $r$ be the unit row of a group with first row $g\le r$ that
reads clause $E$. Every other row $r'$ of the group receives
$(s,\mathit{lit}_{r'},t)$ and the range check $g-t-1\in[0,2^h)$ holds. By
Lemma~1 the tuple was sent by the row with counter $t$, which lies in block
$s$ because the tuple contains $s$, and $t<g\le r$ as integers, since $g$ and
$t$ are both row counters in $[0,2^h)$ and $2^{h+1}<p$. By induction,
$\tau(\mathit{lit}_{r'})=0$. By Lemma~2, $E$ consists of the literals of the
group and is satisfied by $\tau$, so $\tau(\mathit{lit}_r)=1$, i.e.,
$\tau(-\mathit{lit}_r)=0$. Now consider the conflict group of block $s$. All
its rows are non-unit, so as above all its literals are false under $\tau$,
while it reads a clause that $\tau$ satisfies (Lemma~2). This is a
contradiction.

The comparison with the group start $g$, not with the current row, is
essential. With $t<\mathit{row}$, a non-unit row of the group may cite the
unit row of the same group; then the induction above fails for clauses that
contain both $u$ and $-u$, and the attack of \cref{app:validation} (a
tautology $u\lor\neg u$ that justifies its own unit) shows that this is
exploitable.

\paragraph{Conclusion.} By Lemma~3 and induction on $s$, every generalized
assignment that satisfies $F$ satisfies all $D_s$. The last block of the last
chunk has no \textsc{lit} rows ($\mathit{done}=1$), so $D_{s_{\mathrm{fin}}-1}
=\emptyset$, which no assignment satisfies. Hence $F$ has no generalized
satisfying assignment and, by the embedding, is unsatisfiable. \qed

\paragraph{The monolithic AIR.} The same argument applies with one table,
preprocessed formula columns, and a single range table of height $N$.
Conditions (a) and (c) hold automatically: $N\le 2^{27}$ (the two-adicity of
BabyBear), so the number of receptions and of steps is at most $N$, and
$p-N\ge N$; the hint check $s-h-1\in[0,N)$ is argued as in Lemma~2 with $N$
in place of $2^{30}$.

\section{The Complete AIR}
\label{app:air}

This appendix lists every column and constraint of the RUP table of the
monolithic AIR (\cref{sec:air}) and then the changes in the chunk AIR
(\cref{sec:chunks}). A primed column ($x'$) denotes its value in the next row.
Constraints are imposed on every row, with transition constraints on every
pair of adjacent rows, unless marked \emph{first} or \emph{last} (boundary
constraints). ``$x$ is a bit'' abbreviates $x(x-1)=0$.

\Cref{sec:air} and \cref{ex:trace} show only the main columns of the RUP
table. The exact AIR adds bookkeeping columns: whether the current hint group
has already had a unit, a flag for the last row of a conflict group, whether
the step has \textsc{lit} rows (to recognize the empty clause), the first row
$g$ of the current hint group, the timestamp $t$ and the bus multiplicities as
explicit columns, and the inverse that shows that derived literals are
nonzero. It also specifies the padding of the trace to a power-of-two height
and the boundary constraints on its first and last rows.

\paragraph{Formula table.} Preprocessed columns
$(\mathit{id},\mathit{pos},\mathit{lit},\mathit{last},\mathit{active})$, where
$\mathit{active}=0$ marks padding rows, and one committed multiplicity
column~$m$. Constraint: $(1-\mathit{active})\,m=0$. It sends
$(\mathit{id},\mathit{pos},\mathit{lit},\mathit{last})$ on \bus{CL} with
multiplicity~$m$.

\paragraph{RUP table: columns.}
\begin{center}\footnotesize
\begin{tabular}{@{}ll@{\quad}ll@{}}
\toprule
$r$ & row counter; also the range table &
$\mathit{uacc}$ & the hint group has had a unit \\
$s$ & step id = id of the derived clause &
$\mathit{end}$ & last row of a conflict group \\
$\mathit{isLit}$ & \textsc{lit} row (derived clause) &
$\mathit{hasLits}$ & the step has \textsc{lit} rows \\
$\mathit{isHint}$ & \textsc{hint} row (hint clause) &
$t$ & time at which $\mathit{lit}$ became false \\
$\mathit{pos}$ & position of the literal in its clause &
$m_{\mathrm{CL}}$ & multiplicity on \bus{CL} \\
$h$ & hint clause id &
$m_{\mathrm{FL}}$ & multiplicity on \bus{FL} \\
$\mathit{lit}$ & the literal &
$m_{\mathrm{RG}}$ & multiplicity of the range table \\
$\mathit{last}$ & last literal of the clause &
$\mathit{inv}$ & inverse of $\mathit{lit}$ on \textsc{lit} rows \\
$\mathit{unit}$ & this literal is the unit of its hint &
$\mathit{gs}$ & first row of the current hint group \\
\bottomrule
\end{tabular}
\end{center}
\textsc{pad} rows are those with $\mathit{isLit}=\mathit{isHint}=0$. The only
public value is~$n$, the number of clauses of~$F$.

\paragraph{Row constraints.}
\begin{enumerate}
\item $\mathit{isLit},\mathit{isHint},\mathit{last},\mathit{unit},
  \mathit{uacc},\mathit{hasLits},\mathit{end}$ are bits, and
  $\mathit{isLit}\cdot\mathit{isHint}=0$ (a row has one type).
\item $\mathit{unit}\,(1-\mathit{isHint})=0$ and
  $\mathit{uacc}\,(1-\mathit{isHint})=0$ (units exist only in hints).
\item $\mathit{isLit}\,(\mathit{lit}\cdot\mathit{inv}-1)=0$ (derived literals
  are nonzero).
\item $\mathit{end}=\mathit{isHint}\cdot\mathit{last}\cdot(1-\mathit{uacc})$
  (a hint without a unit is a conflict and ends the step).
\item $m_{\mathrm{CL}}(1-\mathit{isLit})=0$ and
  $m_{\mathrm{FL}}(1-\mathit{isLit}-\mathit{unit})=0$ (only \textsc{lit} rows
  and units send).
\end{enumerate}

\paragraph{Boundary constraints.} \emph{First:} $r=0$,
$\mathit{isLit}+\mathit{isHint}=1$, $s=n+1$, $\mathit{pos}=0$,
$\mathit{hasLits}=\mathit{isLit}$, $\mathit{uacc}=\mathit{unit}$,
$\mathit{gs}=r$. \emph{Last:} $\mathit{isLit}=\mathit{isHint}=0$.

\paragraph{Transition constraints.} With the row-type selectors
$\lambda=\mathit{isLit}(1-\mathit{last})$ (\textsc{lit} row, more literals
follow), $\Lambda=\mathit{isLit}\cdot\mathit{last}$ (last \textsc{lit} row),
$\eta=\mathit{isHint}(1-\mathit{last})$ (hint row, more literals follow),
$\nu=\mathit{isHint}\cdot\mathit{last}-\mathit{end}$ (last row of a hint with a
unit), $\sigma=\lambda+\Lambda+\eta+\nu$ (the step continues), and
$a'=\mathit{isLit}'+\mathit{isHint}'$ (the next row is not padding):
\begin{enumerate}\setcounter{enumi}{5}
\item $r'=r+1$.
\item $\sigma(s'-s)=0$ and $\sigma(\mathit{hasLits}'-\mathit{hasLits})=0$
  (step id and flag are constant within a step).
\item $\lambda(\mathit{isLit}'-1)=0$ and $\lambda(\mathit{pos}'-\mathit{pos}-1)=0$
  (the derived clause continues).
\item $\Lambda(\mathit{isHint}'-1)=0$, $\Lambda\,\mathit{pos}'=0$,
  $\Lambda(\mathit{uacc}'-\mathit{unit}')=0$, $\Lambda(\mathit{gs}'-r')=0$
  (the first hint group starts).
\item $\eta(\mathit{isHint}'-1)=0$, $\eta(h'-h)=0$,
  $\eta(\mathit{pos}'-\mathit{pos}-1)=0$,
  $\eta(\mathit{uacc}'-\mathit{uacc}-\mathit{unit}')=0$,
  $\eta(\mathit{gs}'-\mathit{gs})=0$ (the hint clause continues; since
  $\mathit{uacc}$ is a bit, a group has at most one unit).
\item $\nu(\mathit{isHint}'-1)=0$, $\nu\,\mathit{pos}'=0$,
  $\nu(\mathit{uacc}'-\mathit{unit}')=0$, $\nu(\mathit{gs}'-r')=0$ (the next
  hint group starts).
\item $\mathit{end}\cdot a'(s'-s-1)=0$, $\mathit{end}\cdot a'\,\mathit{pos}'=0$,
  $\mathit{end}\cdot a'(\mathit{gs}'-r')=0$,
  $\mathit{end}\cdot a'(\mathit{hasLits}'-\mathit{isLit}')=0$,
  $\mathit{end}(\mathit{uacc}'-\mathit{unit}')=0$ (after a conflict, the next
  step starts).
\item $\mathit{end}(1-a')\,\mathit{hasLits}=0$ (padding may follow only a step
  that derived the empty clause) and $(1-\mathit{isLit}-\mathit{isHint})\,a'=0$
  (padding is absorbing).
\end{enumerate}

\paragraph{Buses.}
\begin{itemize}
\item \bus{CL}: send $(s,\mathit{pos},\mathit{lit},\mathit{last})$ with
  multiplicity $m_{\mathrm{CL}}$; receive
  $(h,\mathit{pos},\mathit{lit},\mathit{last})$ with multiplicity
  $\mathit{isHint}$.
\item \bus{FL}: send $(s,\ \mathit{lit}-2\,\mathit{unit}\cdot\mathit{lit},\ r)$,
  i.e., $\mathit{lit}$ on \textsc{lit} rows and $-\mathit{lit}$ on units, with
  multiplicity $m_{\mathrm{FL}}$; receive $(s,\mathit{lit},t)$ with multiplicity
  $\mathit{isHint}-\mathit{unit}$.
\item \bus{RG}: the table sends $r$ with multiplicity $m_{\mathrm{RG}}$;
  receive $\mathit{gs}-t-1$ with multiplicity $\mathit{isHint}-\mathit{unit}$
  (so $t<\mathit{gs}$), and $s-h-1$ with multiplicity $\mathit{isHint}$ (so
  $h<s$).
\end{itemize}

\paragraph{Chunk AIR.} The chunk AIR has the same constraints, with these
changes. All columns above, plus $d_{\mathrm{lo}}$, $d_{\mathrm{hi}}$ and
$\mathit{hm}$, are committed in phase~1 as preprocessed columns
(21 in total); the main trace holds only LogUp columns over the degree-4
extension. Public values are $n$, $s_{\mathrm{first}}$, $s_{\mathrm{next}}$, a
bit $\mathit{done}$, the global challenges and the chunk's \bus{CL} sum.
\begin{itemize}
\item First row: $s=s_{\mathrm{first}}$ instead of $s=n+1$.
\item The first part of constraint~13 becomes
  $\mathit{end}(1-a')(s+1-s_{\mathrm{next}})=0$ and
  $\mathit{end}(1-a')(\mathit{hasLits}+\mathit{done}-1)=0$: the chunk ends
  after a conflict, and $\mathit{done}=1$ iff its last step derived the empty
  clause.
\item $\mathit{isLit}(h-s)=0$, so that \bus{CL} uses the same tuple
  $(h,\mathit{pos},\mathit{lit},\mathit{last})$ for sending and receiving.
\item Because $s-h-1$ can now exceed the chunk height, the check $h<s$ uses
  two limbs of 16 and 14 bits against the chunk's range table, which supports
  up to $2^{30}$ steps. Each limb is also looked up after adding a constant
  column, so that the limb bounds hold for every chunk height of at least
  $2^{16}$. In detail, the check is split into limbs:
  $\mathit{isHint}(s-h-1-d_{\mathrm{lo}}-2^{16}d_{\mathrm{hi}})=0$. The range
  table covers $[0,2^{\log h})$ for the chunk height $2^{\log h}$, so the
  limbs are bounded by four lookups
  $d_{\mathrm{lo}},\ d_{\mathrm{lo}}+\mathit{hm},\ d_{\mathrm{hi}},\
  d_{\mathrm{hi}}+\mathit{hm}+2^{16}-2^{14}$, with
  $\mathit{hm}=2^{\log h}-2^{16}$ fixed by $\mathit{hm}'=\mathit{hm}$ and,
  in the last row, $\mathit{hm}=r-(2^{16}-1)$. This gives
  $d_{\mathrm{lo}}<2^{16}$ and $d_{\mathrm{hi}}<2^{14}$.
\item \bus{FL} and \bus{RG} must balance within the chunk, i.e., their sums
  are zero. An honest prover can always achieve this: every \bus{FL} tuple
  carries its step, a received tuple is sent by a row of the same step, and
  chunks are cut only between steps, so sender and receiver lie in the same
  chunk; \bus{RG} queries, including the limbs of $h<s$, are all answered by
  the chunk's own range table. Conversely, a nonzero local sum would mean a
  read without a matching write in the chunk, e.g., a literal claimed false
  in a step without being falsified there, so these sums are not passed to
  the verifier but required to vanish. \bus{CL} uses the
  global challenges, and the chunk's partial sum is a public value; the
  verifier checks that the partial sums of all chunks and of the formula table
  add up to zero. The formula table also computes a Horner fingerprint of its
  preprocessed columns, which the verifier compares with one computed
  from~$F$.
\item Each LogUp term is a column $u$ over the extension with
  $u\cdot(\alpha-\phi)=m$, where $\phi$ is the fingerprint of the tuple and
  $m$ its multiplicity (two terms share a column where the degree permits),
  and a running-sum column accumulates the $u$'s.
\end{itemize}

\paragraph{Binding $F$ in the chunked version.} In the monolithic AIR, the
formula table is split between preprocessed columns, which depend only on
$F$, and a multiplicity column in the main trace, so the verifier can
recompute the preprocessed root from $F$ (\cref{sec:statement}). The chunked
version implements the buses itself, with global challenges derived from
the phase-1 commitments of all parts (\cref{app:logupmath}). Every column
that the LogUp sums depend on, including the multiplicities of the formula
table, must therefore be committed in phase~1, before the challenges are
drawn; the main trace, committed in phase~2, holds only the LogUp columns.
The phase-1 commitment $C_F$ thus covers the multiplicities together with
$F$, and since the verifier does not know the multiplicities, it cannot
recompute $C_F$. Instead, the formula proof $\pi_F$ computes a Horner
fingerprint of its $F$ columns, $\phi=\sum_r g_r\gamma^r$, where $g_r$ is a
random linear combination of the entries of row~$r$, and exposes $\phi$ as a
public value; the verifier computes the same fingerprint from $F$ and
compares. This binds the table to $F$ only if $F$ is fixed before $\gamma$ is
known, so a BLAKE3 digest of $F$ is hashed into the challenges
(\cref{app:logupmath}). Both computations take time linear in~$|F|$.

\section{STARKs in More Detail}
\label{app:stark}

This appendix sketches the STARK machinery that \tool uses as a black box;
see~\cite{Thaler22,Ben-SassonBHR18} for a full treatment. First,
each column is turned into a polynomial. The rows are labeled by field
elements $1,\omega,\omega^2,\dots,\omega^{N-1}$ with $\omega^N=1$, so
multiplying a label by $\omega$ moves one row down. A column with entries
$v_0,\dots,v_{N-1}$ becomes the unique polynomial $T$ of degree ${<}N$ with
$T(\omega^i)=v_i$, and $T(\omega x)$ then describes the next row.

Substituting the column polynomials into a constraint, which describes a
valid transition rule of the execution, yields a polynomial $C$. For example, the rule $x'=x+1$
becomes $C(x)=T(\omega x)-T(x)-1$, and $C(\omega^i)=0$ iff the rule
holds at row~$i$. The prover would like to convince the verifier that
$C$ holds for every relevant row, but since the verifier never receives
the (large) trace, this cannot be done directly.

Since $C(a)=0$ iff $(x-a)$ divides $C$, the constraint holds on all
rows iff $C$ is divisible by $Z(x)=\prod_i(x-\omega^i)$. $Z$ has a
succinct closed form, $Z(x)=x^N-1$ (divided by $x-\omega^{N-1}$ for a
transition rule, which does not apply to the last row), so the verifier can
evaluate it itself in $O(\log N)$ operations.
Then, the prover commits to the quotient $Q=C/Z$, and the verifier
checks $C(z)=Q(z)\,Z(z)$ at a few random points $z$, where the prover
must reveal the values of the columns and of $Q$. If even one row is
invalid, no such polynomial $Q$ exists, and the check fails with high
probability.

For such checks, the polynomials are evaluated on many more points
than the $N$ rows (their \emph{low-degree extension}). The prover
\emph{commits} to these evaluations by publishing the root of a Merkle
tree over them: a 32-byte fingerprint that binds it to the whole
table, so that any entry it reveals later comes with a short path
proving that it is the committed one. FRI~\cite{Ben-SassonBHR18fri}
checks that the committed data really is of low degree, rather than
arbitrary values that pass the spot checks. Finally, the verifier's
random choices are replaced by hashes of the prover's messages (the
Fiat-Shamir transform~\cite{FiatS86}), so the interaction becomes a
single string, the proof, that anyone can check later.  The proof has
size $O(\log^2 N)$ and is verified in time $O(\log^2 N)$: a trace a
million times longer costs only a few times more to verify.

Security is set by the \emph{blowup} (how far columns are extended),
the number of FRI \emph{queries} (spot checks), and bits of
\emph{proof-of-work} (the prover must find a hash with $b$ leading
zero bits before the queries are drawn, which makes each cheating
attempt $2^b$ times more expensive). \emph{Preprocessed} columns are
fixed in advance and committed by the verifier itself, so they act as
a verification key.  \emph{Public values} are numbers that the proof
exposes and the verifier checks against the statement, such as the
number of clauses of $F$. Several AIRs (``tables'') can share one
batch STARK.

\paragraph{Security level.} With our FRI parameters (\cref{sec:soundness}),
the proofs have $\approx$100 bits under the usual conjecture, about 58 bits under
the proven analysis (based on the Johnson bound from coding theory, which
needs more queries for the same level), and recent work disproves the strongest
form of the conjecture~\cite{CritesS25} and shows attacks in some small-field
regimes~\cite{FenziS25}. A configuration with $\approx$100 proven bits (blowup 4 and 84 queries in
both layers) costs 1.6--1.8 times more end-to-end prover time on $\mathrm{PHP}_8$ and
$\mathrm{rand}_{250}$ (pigeonhole and random 3-CNF formulas, \cref{app:rq3all}), and doubles the root proof to 633--639\KB, which still verifies in
under 40\,ms.

\section{LogUp in Detail}
\label{app:logupmath}

\paragraph{LogUp.}
Each row may send or receive tuples
$(a_1,\dots,a_r)$ on a bus with a multiplicity $m$. After the trace is
committed, the verifier draws random challenges $\alpha,\beta$ and each tuple
contributes $m/(\alpha - \sum_i \beta^{i-1} a_i)$ to a running sum. The total
is a rational function of $\alpha$ that is identically zero exactly when
every received tuple was sent, and a nonzero one vanishes at a random point
only with negligible probability. The challenges come from a degree-4
extension of $\Fp$ ($\approx2^{124}$ elements), as $p\approx 2^{31}$ alone
would make a lucky guess too likely. Multiplicities are
counted modulo $p$: a tuple received $p$ times looks as if it was never
received, which is why the verifier bounds the number of rows
(\cref{sec:soundness}).

\paragraph{Buses in Plonky3.} After the main trace is committed and the
LogUp challenges are drawn, the framework adds to each table an auxiliary
trace, committed separately, that holds a running sum of the LogUp terms
over the extension field, and the verifier checks that the final sums of
each bus add up to zero across all tables. We thus get buses from the
framework (Plonky3's lookup module) rather than building them ourselves,
except in the chunked version (\cref{app:logup}).

\paragraph{Global challenges.} In the chunked AIR, the challenges
$\alpha,\beta,\gamma$ are derived with Poseidon2 from a BLAKE3 digest of $F$, $k$, $h$
and a Poseidon2 hash chain over $(C_F,C_1,\dots,C_k)$, where $k$ is the number of chunks and $C_F$,
$C_j$ are the phase-1 commitments of the formula table and the chunks. This is
Fiat-Shamir across chunks: a prover who could choose a chunk after seeing the
challenges could pick values that balance the bus for a false trace.
Hashing the clauses of $F$, not only $n=|F|$, matters as well: $\pi_F$ checks
only the fingerprint of $F$ at $\gamma$, so a prover who knew $\gamma$ first
could change a few literals of $F$ without changing that fingerprint. The hash
chain over the commitments is computed inside the recursive circuit; the
verifier adds the digest of $F$ when it checks the root. All three buses use the global
challenges; Plonky3's built-in LogUp, with per-proof challenges, would
suffice for the local buses, but its proofs could not be verified by the
recursion circuits (\cref{app:logup}).

\section{Recursion Details}
\label{app:recursion}

\begin{description}
\item[State.] $\sigma=(s,\mathit{done},n,\mathit{acc},h,\alpha,\beta,\beta^2,\beta^3)$
  (31 field elements): the next step number, whether the empty clause has
  been derived, the number of clauses, the accumulated \bus{CL} sum, the hash
  chain, and the challenges.
\item[Leaves.] A leaf circuit verifies $m$ consecutive chunk proofs and
  exports $\sigma_{\mathrm{in}}\to\sigma_{\mathrm{out}}$. The circuit computes
  $\mathit{acc}_{\mathrm{out}}=\mathit{acc}_{\mathrm{in}}+S_j$ and
  $h_{\mathrm{out}}=H(h_{\mathrm{in}},C_j)$ itself, from each verified proof.
  Inside a leaf, chunk $i+1$ is verified against the output state of chunk
  $i$, so that a leaf over non-consecutive or reordered chunks cannot be
  proved. Each slot has an activity bit; the active slots must form a prefix,
  and an inactive slot leaves the state unchanged, so that one leaf circuit
  serves every leaf, including the last.
\item[Merges.] Each inner node verifies two proofs, checks
  $\sigma^{\mathrm{left}}_{\mathrm{out}}=\sigma^{\mathrm{right}}_{\mathrm{in}}$,
  and adds their chunk counters. The tree has a fixed depth $D$; a missing
  child is an \emph{identity} node, a leaf with no active slot that proves
  $\sigma\to\sigma$. Thus one root circuit, and one verification key, serves
  all certificates with the same $(h,m,D)$.
\item[Root.] The initial and final states must be
  \[\sigma_{\mathrm{init}}=(n+1,\ast,n,0,H(C_F),g)
    \quad\text{and}\quad
    \sigma_{\mathrm{final}}=(\ast,1,n,-S_F,h_k,g),\]
  the counter must equal $k$, the challenges $g$ are those derived from $h_k$
  and a hash of $F$, and the small formula proof $\pi_F$ is verified
  directly. Phase~1 is cheap and per-chunk; only 32 bytes per chunk flow into
  the challenge derivation.
\item[Parameters.] The recursion layer uses blowup 4, 42 FRI queries and 16
  bits of proof-of-work, matching the $\approx$100-bit conjectured security
  of the inner layer.
\end{description}

\paragraph{Why multi-chunk leaves.} A merge verifies two recursive proofs
and costs 5--7\,s, while a leaf verifies $m$ chunk proofs and costs about
20\,s for $m=8$; with $m$ chunks per leaf, the tree has $\lceil k/m\rceil$
real leaves instead of $k$; the fixed shape adds about two minutes (an
identity leaf and about $2D$ merges).

\section{Built-in LogUp and Recursion}
\label{app:logup}

Our first version used Plonky3's
built-in LogUp, with per-proof challenges, for the local buses. These proofs
verified natively, but the recursive verifier circuit of
Plonky3-recursion~\cite{Plonky3rec} produced unverifiable proofs for them (an
imbalance in an internal witness bus of the circuit prover), while working for
proofs without built-in LogUp. We therefore implement all three buses
manually with the global challenges. This is sound because the tuples of
\bus{FL} and \bus{RG} depend only on committed columns. It costs a wider main
trace: we pair the LogUp terms of the local buses, so that one extension-field
column holds $m_a/d_a+m_b/d_b$, enforced as $u\,d_a d_b=m_a d_b+m_b d_a$, while
the constraint degree stays at~3; this gives 32 main-trace columns instead of 8.
A similar issue appears when two public inputs of the recursive circuit are
connected by an equality; we avoid it by passing the same target to both
sub-verifiers.

\section{Soundness Testing}
\label{app:validation}

We complement \cref{thm:air} with tests in two rounds: the first at chunk
heights $2^{16}$ to $2^{18}$, the second at $2^{17}$ to $2^{23}$. Both ran on
the final AIRs; the constraints have not changed since.

\paragraph{Summary of the first round.}
Mutation testing: all invalid mutations of honest proofs (dropped, swapped or
redirected hints, flipped or dropped literals) are rejected, 187 of 187 in the
monolithic AIR and 35 of 35 per chunk height in the chunked AIR.
Hand-crafted attacks on satisfiable formulas, among them a circular
justification, a hint to a later clause (within a chunk and across chunks), a
hint to the current step, a tautology that justifies its own unit, and a
variable whose field element aliases the negation of another, are all
rejected, while honest controls are accepted. Structural tampering with chunk
sequences, bus sums, commitments and leaves is rejected. A trace-level fuzzer
produced 24,000 mutated traces, and each of the 444 that were accepted decodes
to a valid LRAT proof; an exact bounded SMT model of both AIRs and the
verifier's checks finds no accepted trace for a satisfiable formula in 165
queries (up to 20 rows, chunk heights $2^{16}$ to $2^{27}$; 8 further queries
time out). Ablations show that each range check is necessary: without the
timestamp check, the check $\mathit{hint}<\mathit{step}$, or the comparison
with the group start, the corresponding attack is accepted, and the SMT model
finds these attacks within a second. Only targeted attacks exercise the last
check, which is why we also mechanized \cref{thm:air}. The paragraphs below
give the details.

\paragraph{Mutation testing.} We mutate honest LRAT proofs from our DPLL
solver and from \cadical: drop a hint, flip a literal of a derived clause,
swap two hints, drop a literal from a derived clause, redirect a hint to
another older clause, and redirect a hint to a later clause. We keep only
mutations that make the LRAT proof invalid according to an independent
Python checker, and then generate the ``closest'' trace with a lenient witness
generator that does not stop at the first error. In the monolithic AIR,
187 of 187 such mutations on six instances were rejected; in the chunked AIR,
35 of 35 on the pigeonhole formula $\mathrm{PHP}_7$ (\cref{app:rq3all}) were rejected both with $h=16$ (8 chunks) and
with $h=18$ (2 chunks).

\paragraph{Hand-crafted attacks.} On satisfiable formulas, we construct
traces for a circular justification (\cref{sec:air}), a hint that refers to a
later clause (within a chunk and across chunks), a hint that refers to the
current step (at $h=16,17,18$), a partial read of a clause, a proof that ends
without the empty clause, a formula with variable $p-1$, whose field element
is the negation of variable~1, and a unit that justifies itself through a
tautology: from $F=\{\neg a\}$, derive $a\lor\neg a$ (a valid RUP step) and
then use it with unit $a$, citing $\neg a$ as false because of that very
unit, both with $a\lor\neg a$ derived and in $F$. All are rejected. As
positive controls, the honest refutation of $\{a,\neg a\}$, an honest lemma
that crosses a chunk boundary, and honest proofs with a hint distance above
$2^{16}$ at $h=17$ and $h=18$ are accepted.

\paragraph{Structural tampering.} For chunked proofs of $\mathrm{PHP}_7$
($h=16$ and $h=18$), we drop the last chunk, drop a middle chunk, swap two
chunks, change one chunk's \bus{CL} sum, move bus mass between two chunks
while preserving the total, swap chunk commitments, splice in a chunk proof
from another run, and claim that the last chunk does not derive the empty
clause. All are rejected, most already by the Fiat-Shamir binding of the
challenges to the commitments, while the honest proof is accepted. For the
multi-chunk leaves, a leaf over chunks $0,2$ (a gap) or $1,0$ (reversed)
cannot be proved, because the in-circuit verifier of the second chunk fails,
while chunks $0,1$ are accepted. In every recursive run, we also check that
changing one element of the root statement causes rejection and that the
bound $k\cdot 2^h<p$ is enforced.

\paragraph{Automated search.} The fuzzer mutates the rows of honest traces
(every field of a row, and row insertion, deletion and swaps), fills in the
multiplicities honestly, proves and verifies; each accepted trace is decoded
back to LRAT and checked natively (24,000 mutations of six proofs). The SMT
model encodes the monolithic and chunked AIRs with exact bus semantics for
up to two chunks and asks for an accepted trace of a satisfiable formula
(nine small formulas, including a tautology and a duplicate literal, at
abstract chunk heights $2^{16}$ to $2^{27}$). It is complete on honest
refutations, and with an ablated check it finds the corresponding attack.

\paragraph{Ablations.} A build without the timestamp check accepts the
circular attack and both tautology attacks; a build without
$\mathit{hint}<\mathit{step}$ accepts the later-clause and current-step
attacks (in the chunked AIR also across chunks); and a build that compares
$t$ with the current row instead of the group start accepts the tautology
attacks, in both AIRs. Each ablation leaves all other attacks rejected and
all honest controls accepted.

\paragraph{Second round: large chunk heights.} The second round ran at chunk
heights $2^{17}$ to $2^{23}$ (one chunk of $2^{24}$ rows does not fit in
15\GB). With the monolithic trace padded to $2^{17}$--$2^{22}$ rows, 28 of 28
attacks are rejected; the chunked AIR rejects 36 of 36 attacks, among them a
hint to the current step at every height from $2^{16}$ to $2^{23}$, and 8 of 8
honest controls are accepted, including hint distances above $2^{16}$.
Composition tampering is rejected 40 of 40 times, mutated LRAT proofs 31 of 31
(monolithic) and 97 of 97 (chunked) times, and leaf tampering 4 of 4 times. A
new trace-level fuzzer for chunked proofs, which also moves rows across chunk
boundaries and decomposes the hint distance into other limbs, produced 10,500
mutants; each of the 470 accepted ones is a valid refutation (some with a
redundant hint). The monolithic fuzzer produced 660 mutants at heights $2^{17}$
and $2^{20}$, and the 13 accepted ones are valid as well. A certificate tamper
test changes every element of the root statement (by $\pm1$ and to 0), every
public value of the formula proof, the chunk height and the circuit identity,
the CNF (a clause or a literal dropped, a unit clause added), and 40 random bits
of the root proof, and splices in parts of another certificate: all 1,329
tampered certificates of $\mathrm{PHP}_8$ (at heights $2^{18}$ to $2^{20}$),
$\mathrm{rand}_{250}$ and $\mathrm{PHP}_9$ are rejected. The SMT model finds no
forgery in 135 queries (nine satisfiable formulas, monolithic heights up to
$2^{27}$, chunk heights up to $2^{24}$, up to two chunks), with no timeouts,
and it finds the known forgeries when a check is removed. After the verifier
last changed (hashing $F$ into the challenges), the certificate tamper test
(268 of 268 tampers rejected for each of $\mathrm{PHP}_8$ and $\mathrm{PHP}_9$)
and the leaf tamper test were repeated with the same outcome.

\section{Monolithic AIR versus zkVM}
\label{app:zkvm}

On the crafted proofs of \cref{tab:air-vs-zkvm} (pigeonhole formulas $\mathrm{PHP}_n$ and random 3-CNF formulas $\mathrm{rand}_v$, \cref{app:rq3all}), the zkVM needs 22--29 RISC-V cycles per byte of LRAT.

\begin{table}[h]
\centering
\caption{Monolithic RUP AIR versus the RISC Zero zkVM on the same \cadical LRAT
proofs. Rows: used rows (trace height). $^\ast$: zkVM time estimated from the
exact cycle count (segments of $2^{20}$ cycles) and the median rate of the
ten real zkVM proofs on this machine (2,870 cycles/s).}
\label{tab:air-vs-zkvm}
\setlength{\tabcolsep}{3.5pt}
\scriptsize
\begin{tabular}{@{}lrrrrrrrr@{}}
\toprule
Instance & LRAT & Rows (height) & zkVM & AIR & Ratio & Proof & Verify & Memory \\
\midrule
$\mathrm{PHP}_5$ & 9.6\KB & 6.1K ($2^{13}$) & 173\,s & 0.10\,s & 1,600 & 140\KB & 9\,ms & 13\MB \\
$\mathrm{PHP}_6$ & 87\KB & 56K ($2^{16}$) & 892\,s & 0.77\,s & 1,200 & 198\KB & 12\,ms & 73\MB \\
$\mathrm{rand}_{100}$ & 79\KB & 48K ($2^{16}$) & 1,097\,s$^\ast$ & 0.72\,s & 1,500 & 203\KB & 10\,ms & 74\MB \\
$\mathrm{PHP}_7$ & 719\KB & 465K ($2^{19}$) & 1.9\,h$^\ast$ & 5.5\,s & 1,300 & 254\KB & 12\,ms & 553\MB \\
$\mathrm{rand}_{150}$ & 588\KB & 351K ($2^{19}$) & 1.5\,h$^\ast$ & 5.4\,s & 1,000 & 263\KB & 12\,ms & 553\MB \\
$\mathrm{rand}_{200}$ & 4.0\MB & 2.36M ($2^{22}$) & 10.3\,h$^\ast$ & 46\,s & 800 & 334\KB & 17\,ms & 4.3\GB \\
$\mathrm{PHP}_8$ & 7.1\MB & 4.66M ($2^{23}$) & 18.1\,h$^\ast$ & 94\,s & 690 & 356\KB & 17\,ms & 8.5\GB \\
\bottomrule
\end{tabular}
\end{table}

\section{Implementation Details}
\label{app:impl}

\tool consists of the following components.
\begin{description}
\item[\textsf{lrat-core}] A \texttt{no\_std} LRAT checker for RUP steps with
  deletions, used both natively and as zkVM guest code; it was
  cross-checked against the Python checker and rejected all 40 mutations.
\item[\rupair] The witness generator (parsing and trace
  construction), the monolithic RUP AIR (\cref{sec:air}), the chunk AIR and
  the two-phase chunk prover (\cref{sec:chunks}), and the testing harnesses of
  \cref{app:validation}.
\item[\ruprec] Leaf and merge circuits, tree aggregation, and the root
  verifier (\cref{sec:recursion}), on Plonky3-recursion at a pinned commit
  with a small visibility patch.
\item[\textsf{host}/\textsf{guest}] The RISC Zero baseline.
\item[\textsf{tools}] Generators for pigeonhole and random 3-SAT formulas,
  and a small DPLL solver that emits trimmed LRAT, used for testing. Real CDCL
  proofs come from \cadical with \texttt{--lrat --no-binary}.
\end{description}

\paragraph{Reusing phase-1 data.} The low-degree extension and Merkle tree
of each committed witness are kept for phase~2 up to a memory budget (6\GB by
default); chunks beyond it are recomputed. This saves about 13\% of chunk
proving time.

\paragraph{Thread scaling.} On one machine, going from 1 to 4 threads speeds up
proving end to end by 3.2 times on $\mathrm{PHP}_8$ (778 to 245\,s) and 2.3 times on
$\mathrm{rand}_{250}$ (1,506 to 648\,s).

A typical session is
\begin{lstlisting}[basicstyle=\ttfamily\scriptsize,frame=single,columns=fullflexible]
tinylrat-rec keygen 20 tinylrat.vk                       # once: 428 bytes, prints its hash
cadical --lrat --no-binary php8.cnf php8.lrat
lrat-trim --no-binary php8.cnf php8.lrat php8.trim.lrat     # optional
OUT=php8 tinylrat-rec run php8 php8.cnf php8.trim.lrat 20      # -> php8.cert
tinylrat-rec verify php8.cnf php8.cert tinylrat.vk HASH
\end{lstlisting}
The AIR does not depend on the solver: any tool that emits LRAT with RUP
steps can be certified. The chunk interface (a commitment, a public \bus{CL}
sum, a step range) is independent of how the chunk was produced, so other
proof formats can be added as further chunk AIRs that share the clause bus.

\paragraph{Zero knowledge.} A build option gives the monolithic prover
Plonky3's hiding FRI commitment, which randomizes the committed traces so
that opened values reveal nothing about $P$ beyond the trace height, at
about 4 times the prover time and memory ($2^{21}$ rows fit in 15\GB) and
100\KB more proof. The chunked prover is not zero-knowledge: its phase-1
commitments are not randomized, and the root reveals partial \bus{CL} sums.
The current \zkprover release, which adds zero knowledge, could not prove
even eca6 (\cref{sec:satcomp}) within 15\GB of memory; \tool's
zero-knowledge build proves its eca14 proof in 91\,s and 8.0\GB, and
\cadical's in 3.4\,s.

\section{RQ3: Parallelism}
\label{app:parallel}

Without a cluster, we estimate multi-machine proving by scheduling the
measured task times on $M$
machines like ours, longest first with a barrier between stages, ignoring
data transfer. The model reproduces the measured totals of
\cref{tab:satcomp-all} ($M=1$, including parsing) within 0.4\%. For
satch2ways12u (61\MB, 31 chunks, \cref{tab:recursion}), the estimate is
271\,s on 4 machines, 123\,s on 16 and 103\,s on 31, instead of 894\,s; on
the 40 trimmed proofs of 300\MB or more (57--1,869 chunks), it is
107--230\,s with one machine per chunk, instead of 1,452--43,312\,s (for
the largest, 865\,s on 64 machines and 365\,s on 256); the critical path
is then one chunk, one leaf and the merges of the
fixed tree.

\paragraph{Summary.} Proving parallelizes well, because the chunks are
proved independently and the tree has logarithmic depth. With one machine
per chunk, the estimated end-to-end time no longer grows with the proof: it
stays at a few minutes (107--230\,s) for proofs of 300\MB or more, where a
single machine needs up to 12 hours. What remains is the fixed critical
path of one chunk, one leaf and the merges. These are estimates from
measured task times that ignore data transfer between machines; running
the experiment on an actual cluster is left for future work.

\section{RQ2 on Crafted Formulas}
\label{app:rq3all}

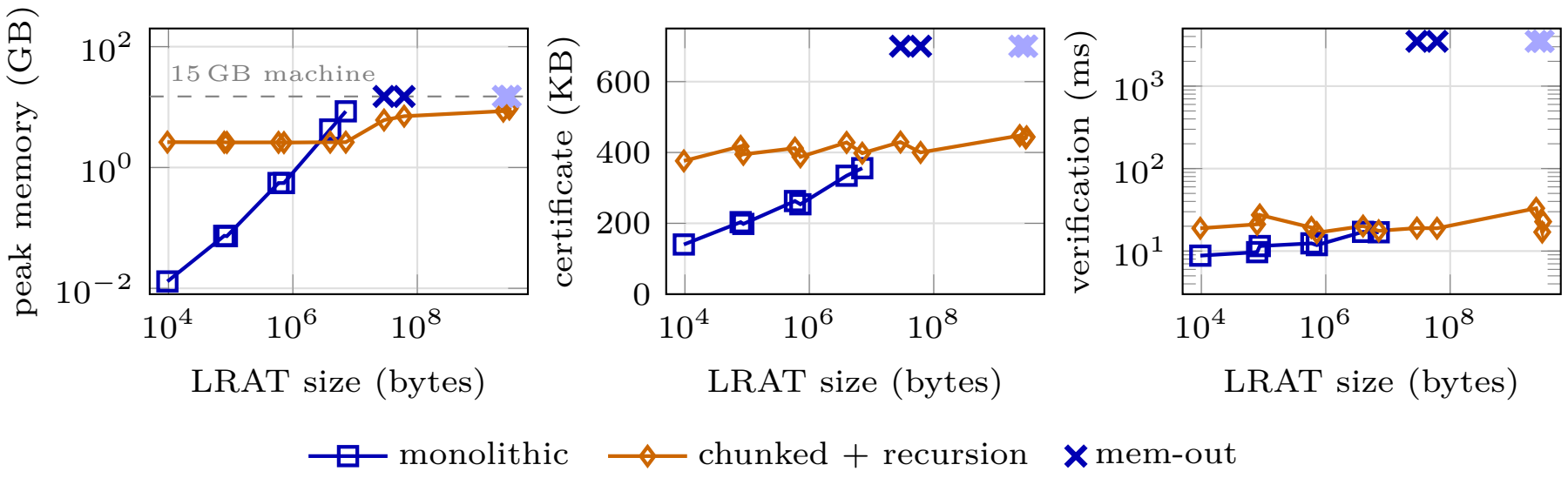
\begin{figure}[h]
\centering
\begin{tikzpicture}
\begin{groupplot}[group style={group size=3 by 1,horizontal sep=1.05cm},
  width=0.365\textwidth, height=3.6cm, xmode=log, xmin=5e3, xmax=6e9,
  xtick={1e4,1e6,1e8}, xlabel={LRAT size (bytes)},
  tick label style={font=\scriptsize}, label style={font=\scriptsize},
  ylabel shift=-3pt, grid=major, grid style={gray!25},
  legend style={font=\scriptsize,draw=none,legend columns=3,cells={anchor=west},
    /tikz/every even column/.append style={column sep=6pt}}]
\nextgroupplot[ylabel={peak memory (GB)},ymode=log,ymin=0.008,ymax=200,legend to name=rqthreelegendc]
\addplot[mark=square,mark options={solid,fill=white},blue!70!black,thick] coordinates {(9615,0.013) (78781,0.074) (86916,0.073) (587806,0.553) (718579,0.553) (3978868,4.257) (7095071,8.506)};
\addplot[mark=diamond,mark options={solid,fill=white},orange!80!black,thick] coordinates {(9615,2.627) (78781,2.617) (86916,2.6) (587806,2.606) (718579,2.585) (3978868,2.626) (7095071,2.623) (29218947,6.098) (61476217,7.066) (2413719075,8.575) (3016817076,9.284) (3121060006,9.866)};
\addplot[only marks,mark=x,mark size=3pt,blue!70!black,very thick] coordinates {(29218947,15) (61476217,15)};
\addplot[only marks,mark=x,mark size=3pt,blue!35,very thick,forget plot] coordinates {(2413719075,15) (3016817076,15) (3121060006,15)};
\addlegendentry{monolithic}
\addlegendentry{chunked + recursion}
\addlegendentry{mem-out}
\addplot[dashed,gray,domain=5e3:5e9,samples=2,forget plot] {15};
\node[font=\tiny,gray,anchor=south west] at (axis cs:6e3,15) {15\,GB machine};
\nextgroupplot[ylabel={certificate (KB)},ymode=normal,ymin=0,ymax=750]
\addplot[mark=square,mark options={solid,fill=white},blue!70!black,thick] coordinates {(9615,140.2) (78781,203.3) (86916,198.3) (587806,262.9) (718579,253.8) (3978868,334.4) (7095071,355.6)};
\addplot[mark=diamond,mark options={solid,fill=white},orange!80!black,thick] coordinates {(9615,376.2) (78781,417.3) (86916,394.7) (587806,412.2) (718579,387.6) (3978868,428.3) (7095071,398) (29218947,429.4) (61476217,400.1) (2413719075,447.7) (3016817076,440.8) (3121060006,444)};
\addplot[only marks,mark=x,mark size=3pt,blue!70!black,very thick] coordinates {(29218947,700) (61476217,700)};
\addplot[only marks,mark=x,mark size=3pt,blue!35,very thick,forget plot] coordinates {(2413719075,700) (3016817076,700) (3121060006,700)};
\nextgroupplot[ylabel={verification (ms)},ymode=log,ymin=3,ymax=5000]
\addplot[mark=square,mark options={solid,fill=white},blue!70!black,thick] coordinates {(9615,8.8) (78781,9.7) (86916,11.5) (587806,12.4) (718579,11.8) (3978868,17.1) (7095071,16.9)};
\addplot[mark=diamond,mark options={solid,fill=white},orange!80!black,thick] coordinates {(9615,18.9) (78781,21.1) (86916,27.4) (587806,19.3) (718579,16.7) (3978868,20.1) (7095071,17.6) (29218947,19) (61476217,18.9) (2413719075,33) (3016817076,17) (3121060006,22.7)};
\addplot[only marks,mark=x,mark size=3pt,blue!70!black,very thick] coordinates {(29218947,3500) (61476217,3500)};
\addplot[only marks,mark=x,mark size=3pt,blue!35,very thick,forget plot] coordinates {(2413719075,3500) (3016817076,3500) (3121060006,3500)};
\end{groupplot}
\end{tikzpicture}\\[1pt]
\ref*{rqthreelegendc}
\caption{\Cref{fig:rq3} on the crafted formulas of \cref{tab:recursion-all}:
monolithic AIR versus chunking with recursion on the same \cadical proofs.
$\times$: the monolithic prover runs out of memory (light, for the
2.4--3.1\GB proofs: not run). The dashed line is the memory of the machine.}
\label{fig:rq3-crafted}
\end{figure}

We repeat RQ2 on pigeonhole formulas $\mathrm{PHP}_n$ ($n+1$ pigeons, $n$
holes) and random 3-CNF formulas with $v$ variables and $4.3v$ clauses
($\mathrm{rand}_v$), which give unsatisfiable formulas with a wide range of
proof lengths and small formulas; proofs come from \cadical. On these
formulas the monolithic AIR runs for milliseconds to about a minute, so that
noise matters; for it (here and in \cref{tab:air-vs-zkvm}) we report the
median of 3 runs.
\Cref{tab:recursion-all,fig:rq3-crafted} compare the monolithic AIR with
chunking and recursion. On these proofs the monolithic AIR proves
75--130\KB of LRAT per second, 690--1,600 times the rate of the zkVM
(\cref{tab:air-vs-zkvm}), using about 0.6 rows per byte of LRAT and
10--20\,$\mu$s per row; its memory grows linearly, at about 1.8\KB per row,
and it runs out of memory from 29\MB of LRAT on. With chunking, memory
levels off at 6.4--7.6\GB from 61\MB of LRAT on; chunk proving alone
(\cref{tab:chunked}) handles $\mathrm{PHP}_{10}$, with 569\MB of LRAT (3.1M
steps, 389M rows), in 3.0 hours and 7.6\GB, where the monolithic AIR would
need about 700\GB. End to end, random 3-SAT proofs of 2.4\GB
($\mathrm{rand}_{376}$, untrimmed), 3.0\GB ($\mathrm{rand}_{375}$, trimmed)
and 3.1\GB ($\mathrm{rand}_{380}$, trimmed, 1,734 chunks) take 9.3, 12.3 and
12.9 hours (72, 68 and 67\KB/s) and at most 9.9\GB, with certificates of
376--448\KB that verify in 17--33\,ms. For $\mathrm{PHP}_9$ (40 chunks), the
model of \cref{app:parallel} estimates 348\,s on 4 machines, 178\,s on 16 and 138\,s on 40,
instead of 1,103\,s.

\begin{table}[h]
\centering
\caption{Crafted and random instances, with the monolithic AIR
and with chunking and recursion (configuration of \cref{tab:recursion}) on
the same \cadical proofs (monolithic: medians of three runs). Mem-out: the monolithic
prover is killed by the out-of-memory handler of the 15\GB machine.
$^\dagger$Not run: it already runs out of memory at 29\MB.
The three largest proofs are single runs.}
\label{tab:recursion-all}
\setlength{\tabcolsep}{3pt}
\setlength{\aboverulesep}{0pt}\setlength{\belowrulesep}{0pt}\renewcommand{\arraystretch}{1.2}
\scriptsize
\begin{tabular}{@{}lr|rrrr|rrrrr@{}}
\toprule
& & \multicolumn{4}{c|}{Monolithic} & \multicolumn{5}{c}{Chunked + recursion} \\
Instance & LRAT & Time & Mem. & Proof & Verify & $k$ & Total & Mem. & Cert. & Verify \\
\midrule
$\mathrm{PHP}_5$ & 9.6\KB & 0.10\,s & 13\MB & 140\KB & 9\,ms & 1 & 177\,s & 2.6\GB & 376\KB & 19\,ms \\
$\mathrm{rand}_{100}$ & 79\KB & 0.72\,s & 74\MB & 203\KB & 10\,ms & 1 & 178\,s & 2.6\GB & 417\KB & 21\,ms \\
$\mathrm{PHP}_6$ & 87\KB & 0.77\,s & 73\MB & 198\KB & 12\,ms & 1 & 176\,s & 2.6\GB & 395\KB & 27\,ms \\
$\mathrm{rand}_{150}$ & 588\KB & 5.4\,s & 553\MB & 263\KB & 12\,ms & 1 & 182\,s & 2.6\GB & 412\KB & 19\,ms \\
$\mathrm{PHP}_7$ & 719\KB & 5.4\,s & 553\MB & 254\KB & 12\,ms & 1 & 168\,s & 2.6\GB & 388\KB & 17\,ms \\
$\mathrm{rand}_{200}$ & 4.0\MB & 46\,s & 4.3\GB & 334\KB & 17\,ms & 3 & 226\,s & 2.6\GB & 428\KB & 20\,ms \\
$\mathrm{PHP}_8$ & 7.1\MB & 94\,s & 8.5\GB & 356\KB & 17\,ms & 5 & 208\,s & 2.6\GB & 398\KB & 18\,ms \\
$\mathrm{rand}_{250}$ & 29\MB & \multicolumn{4}{c|}{mem-out (killed at 13.6\GB)} & 17 & 571\,s & 6.1\GB & 429\KB & 19\,ms \\
$\mathrm{PHP}_9$ & 61\MB & \multicolumn{4}{c|}{mem-out (killed at 13.6\GB)} & 40 & 1,103\,s & 7.1\GB & 400\KB & 19\,ms \\
$\mathrm{rand}_{376}$ & 2.4\GB & \multicolumn{4}{c|}{mem-out$^\dagger$} & 1,281 & 33,600\,s & 8.6\GB & 448\KB & 33\,ms \\
$\mathrm{rand}_{375}$ & 3.0\GB & \multicolumn{4}{c|}{mem-out$^\dagger$} & 1,636 & 44,386\,s & 9.3\GB & 441\KB & 17\,ms \\
$\mathrm{rand}_{380}$ & 3.1\GB & \multicolumn{4}{c|}{mem-out$^\dagger$} & 1,734 & 46,610\,s & 9.9\GB & 444\KB & 23\,ms \\
\bottomrule
\end{tabular}
\end{table}

\begin{table}[h]
\centering
\caption{Chunk proofs only, without recursion ($2^{18}$ rows per chunk).
``Proofs'' is the total size of all chunk proofs, which is linear in $k$.
Memory includes the bounded phase-1 cache. The default chunk size for
end-to-end runs is $2^{20}$ rows.}
\label{tab:chunked}
\setlength{\tabcolsep}{4pt}
\scriptsize
\begin{tabular}{@{}lrrrrrrr@{}}
\toprule
Instance & LRAT & Chunks & Time & KB/s & Proofs & Verify & Memory \\
\midrule
$\mathrm{PHP}_8$      & 7.1\MB & 18 & 91\,s & 78 & 4.1\MB & 177\,ms & 1.6\GB \\
$\mathrm{rand}_{250}$ & 29\MB & 66 & 349\,s & 84 & 14.8\MB & 0.6\,s & 5.2\GB \\
$\mathrm{PHP}_9$      & 61\MB & 160 & 992\,s & 62 & 35.7\MB & 1.6\,s & 6.4\GB \\
$\mathrm{rand}_{300}$ & 113\MB & 252 & 1,589\,s & 71 & 56\MB & 2.4\,s & 6.5\GB \\
$\mathrm{PHP}_{10}$   & 569\MB & 1,485 & 10,730\,s & 53 & 331\MB & 15.5\,s & 7.6\GB \\
\bottomrule
\end{tabular}
\end{table}

\section{All SAT Competition Instances}
\label{app:satcomp}

\textsf{lrat-trim} takes 773\,s for all 125 proofs and shrinks them from
95.1\GB to 54.3\GB (to a median of 57\% on the 97 proofs of 20\MB or
more). On 11
instances the trimmed proof is larger (Trim.\ $>$ LRAT): \textsf{lrat-trim} adds
deletion steps for the original clauses that the refutation does not use,
which dominate when the formula is large (99.7\% of the 9.2\MB of
MVD\_ADS\_S3\_5\_5, whose formula has 22\MB).

\begin{table}[p]
\centering
\caption{The 118 certified instances of the random SAT Competition sample
(\cref{sec:satcomp}), sorted by LRAT size (part 1 of 3). Family: competition
family; CNF: formula size; Mono: prover time of the monolithic AIR on the
same trimmed proof (m.o.: out of memory in 15\GB). Other columns as in
\cref{tab:satcomp}.}
\label{tab:satcomp-all}
\setlength{\tabcolsep}{1.6pt}
\scriptsize
\resizebox{\textwidth}{!}{%
\begin{tabular}{@{}llrrrrrrrrrrrr@{}}
\toprule
Instance & Family & CNF & LRAT & Trim. & $k$ & Time & KB/s & Proof (KB) & Verify & Mem. & Mono & cake\_lpr & lrat-check \\
\midrule
Steiner-9-5-bce & cover & 1\KB & 1.8\KB & 2.4\KB & 1 & 169\,s & $<$1 & 328+47 & 22\,ms & 2.6\GB & 0.0\,s & 2\,ms & 17\,ms \\
arles\_thres20\_p10\_r7475 & p-center & 157\KB & 41\KB & 45\KB & 1 & 164\,s & $<$1 & 331+155 & 34\,ms & 2.6\GB & 0.4\,s & 18\,ms & 21\,ms \\
arles\_thres20\_p10\_r7340 & p-center & 156\KB & 41\KB & 45\KB & 1 & 204\,s & $<$1 & 328+152 & 34\,ms & 2.6\GB & 0.5\,s & 23\,ms & 42\,ms \\
Break\_unsat\_04\_03.xml & scheduling & 12\KB & 81\KB & 78\KB & 1 & 177\,s & $<$1 & 330+101 & 30\,ms & 2.6\GB & 0.8\,s & 7\,ms & 20\,ms \\
MVD\_ADS\_S3\_5\_5 & relational-dependencies & 22\MB & 288\KB & 9.2\MB & 1 & 210\,s & 44 & 329+318 & 1,366\,ms & 7.1\GB & 82.5\,s & 3.0\,s & 533\,ms \\
gm16sparrc & multiplier-verification & 1.5\MB & 981\KB & 1.6\MB & 1 & 167\,s & 10 & 325+209 & 104\,ms & 2.6\GB & 7.5\,s & 223\,ms & 78\,ms \\
MVD\_ADS\_S10\_6\_6 & relational-dependencies & 12\MB & 987\KB & 4.5\MB & 1 & 193\,s & 23 & 328+296 & 725\,ms & 3.7\GB & 40.0\,s & 1.8\,s & 339\,ms \\
MVD\_ADS\_S9\_6\_6 & relational-dependencies & 21\MB & 1.2\MB & 7.3\MB & 1 & 284\,s & 26 & 329+314 & 1,320\,ms & 7.0\GB & 68.5\,s & 5.5\,s & 618\,ms \\
Steiner-27-10-bce & cover & 5.6\KB & 1.3\MB & 1.2\MB & 1 & 178\,s & 6 & 330+85 & 24\,ms & 2.6\GB & 11.1\,s & 79\,ms & 42\,ms \\
pbl-00070.shuffled-as.\ldots & pebbling & 269\KB & 1.7\MB & 615\KB & 1 & 170\,s & 4 & 326+164 & 36\,ms & 2.6\GB & 5.7\,s & 133\,ms & 46\,ms \\
MVD\_ADS\_S7\_6\_6 & relational-dependencies & 20\MB & 2.3\MB & 7.4\MB & 1 & 229\,s & 32 & 325+318 & 1,265\,ms & 7.0\GB & 69.5\,s & 3.8\,s & 429\,ms \\
grid-pbl-0150.shuffled\ldots & pebbling & 1.2\MB & 4.1\MB & 4.2\MB & 1 & 205\,s & 20 & 329+211 & 104\,ms & 2.6\GB & 12.6\,s & 426\,ms & 107\,ms \\
mrpp\_8x8\#22\_10 & planning & 1.4\MB & 5.2\MB & 991\KB & 1 & 159\,s & 6 & 329+211 & 72\,ms & 2.6\GB & 3.2\,s & 260\,ms & 60\,ms \\
6s184 & miter & 1.6\MB & 5.3\MB & 6.5\MB & 1 & 169\,s & 38 & 326+211 & 94\,ms & 2.6\GB & 12.9\,s & 578\,ms & 214\,ms \\
MVD\_ADS\_S10\_5\_6 & relational-dependencies & 11\MB & 5.7\MB & 4.3\MB & 1 & 233\,s & 18 & 327+300 & 771\,ms & 3.7\GB & 40.7\,s & 1.5\,s & 403\,ms \\
gm28sparrc & multiplier-verification & 9.3\MB & 6.1\MB & 11\MB & 2 & 197\,s & 54 & 323+275 & 413\,ms & 2.7\GB & 31.0\,s & 2.2\,s & 347\,ms \\
Break\_unsat\_06\_07.xml & scheduling & 63\KB & 8.1\MB & 5.1\MB & 3 & 200\,s & 25 & 325+131 & 26\,ms & 2.6\GB & 44.6\,s & 272\,ms & 113\,ms \\
rand\_net70-40-10.shuffled & miter & 241\KB & 8.4\MB & 3.5\MB & 1 & 161\,s & 22 & 327+169 & 40\,ms & 2.6\GB & 11.3\,s & 297\,ms & 82\,ms \\
beempgsol5b1 & miter & 1.2\MB & 9.2\MB & 5.0\MB & 1 & 184\,s & 27 & 329+210 & 102\,ms & 2.6\GB & 12.7\,s & 361\,ms & 133\,ms \\
6s167-opt & miter & 191\KB & 12\MB & 1.3\MB & 1 & 159\,s & 8 & 327+153 & 31\,ms & 2.6\GB & 5.8\,s & 115\,ms & 47\,ms \\
barman-pfile06-022.sas\ldots & planning & 63\MB & 17\MB & 2.6\MB & 1 & 382\,s & 7 & 327+347 & 2,492\,ms & 13.4\GB & m.o. & 12.7\,s & 1.0\,s \\
hwmcc10-timeframe-expa\ldots & miter & 3.0\MB & 26\MB & 7.2\MB & 2 & 188\,s & 38 & 329+218 & 152\,ms & 2.7\GB & 25.2\,s & 901\,ms & 156\,ms \\
x-epic\_a19-p16\_transition & hardware-model-checking & 3.7\MB & 27\MB & 17\MB & 2 & 219\,s & 80 & 329+230 & 133\,ms & 2.6\GB & 26.5\,s & 1.6\,s & 331\,ms \\
b22 & belpyramid-puzzle & 1.8\MB & 55\MB & 22\MB & 6 & 312\,s & 69 & 327+207 & 90\,ms & 2.8\GB & 98.1\,s & 2.0\,s & 420\,ms \\
9vliw\_bp\_mc.shuffled & hardware-verification & 3.4\MB & 67\MB & 29\MB & 12 & 393\,s & 73 & 330+232 & 136\,ms & 4.6\GB & m.o. & 3.0\,s & 584\,ms \\
satch2ways12u & test-configuration & 616\KB & 72\MB & 61\MB & 31 & 894\,s & 68 & 331+185 & 47\,ms & 7.0\GB & m.o. & 5.7\,s & 1.0\,s \\
lang23.cnf.gz.CP3-cnfm\ldots & miter & 12\MB & 79\MB & 48\MB & 6 & 289\,s & 168 & 322+273 & 431\,ms & 3.6\GB & 105\,s & 7.7\,s & 798\,ms \\
p01\_lb\_05 & scheduling & 2.1\MB & 89\MB & 52\MB & 18 & 525\,s & 98 & 327+231 & 121\,ms & 6.4\GB & m.o. & 3.7\,s & 737\,ms \\
at-least-two-smtlib-qf\ldots & at-least-two-sol & 4.8\MB & 89\MB & 35\MB & 12 & 395\,s & 89 & 328+248 & 209\,ms & 4.6\GB & m.o. & 3.1\,s & 565\,ms \\
spg\_200\_307 & cellular-automata & 41\MB & 92\MB & 27\MB & 7 & 375\,s & 73 & 327+321 & 1,486\,ms & 8.9\GB & 128\,s & 9.9\,s & 868\,ms \\
ps\_200\_323\_70 & cellular-automata & 43\MB & 99\MB & 31\MB & 8 & 358\,s & 88 & 329+322 & 1,508\,ms & 9.2\GB & 137\,s & 10.6\,s & 950\,ms \\
6s166 & miter & 228\KB & 105\MB & 3.2\MB & 1 & 167\,s & 19 & 327+168 & 60\,ms & 2.6\GB & 11.3\,s & 283\,ms & 75\,ms \\
spg\_420\_280 & cellular-automata & 93\MB & 118\MB & 48\MB & 7 & 450\,s & 107 & 326+347 & 2,883\,ms & 13.6\GB & m.o. & 26.1\,s & 2.9\,s \\
b17 & belpyramid-puzzle & 2.7\MB & 119\MB & 58\MB & 20 & 635\,s & 92 & 331+227 & 171\,ms & 7.0\GB & m.o. & 4.7\,s & 853\,ms \\
6s133-sc2014 & miter & 2.3\MB & 121\MB & 76\MB & 31 & 851\,s & 90 & 327+228 & 129\,ms & 7.1\GB & m.o. & 6.5\,s & 1.1\,s \\
ps\_200\_305\_70 & cellular-automata & 40\MB & 134\MB & 58\MB & 23 & 697\,s & 83 & 327+320 & 1,431\,ms & 12.8\GB & m.o. & 12.1\,s & 1.2\,s \\
uniqinv40prop & bitvector & 549\KB & 153\MB & 9.5\MB & 3 & 197\,s & 48 & 323+189 & 47\,ms & 2.6\GB & 47.4\,s & 756\,ms & 178\,ms \\
oddball\_22\_5\_ttf.norma\ldots & oddball-weighing & 10.0\MB & 167\MB & 143\MB & 58 & 1,867\,s & 77 & 329+273 & 406\,ms & 7.9\GB & m.o. & 17.3\,s & 1.9\,s \\
mp1-Nb6T06 & polynomial-multiplication & 260\KB & 168\MB & 107\MB & 53 & 1,483\,s & 72 & 329+168 & 53\,ms & 7.1\GB & m.o. & 9.6\,s & 1.4\,s \\
SCPC-500-19 & set-covering & 381\KB & 171\MB & 133\MB & 69 & 2,048\,s & 65 & 328+189 & 48\,ms & 7.2\GB & m.o. & 15.9\,s & 2.1\,s \\
\bottomrule
\end{tabular}}
\end{table}

\begin{table}[p]
\centering
\caption{\Cref{tab:satcomp-all}, part 2 of 3.}
\setlength{\tabcolsep}{1.6pt}
\scriptsize
\resizebox{\textwidth}{!}{%
\begin{tabular}{@{}llrrrrrrrrrrrr@{}}
\toprule
Instance & Family & CNF & LRAT & Trim. & $k$ & Time & KB/s & Proof (KB) & Verify & Mem. & Mono & cake\_lpr & lrat-check \\
\midrule
manol-pipe-f7nidw & hardware-verification & 17\MB & 179\MB & 33\MB & 7 & 261\,s & 127 & 327+296 & 707\,ms & 5.5\GB & 119\,s & 6.5\,s & 581\,ms \\
oddball\_19\_4\_ttf.norma\ldots & oddball-weighing & 2.1\MB & 222\MB & 191\MB & 81 & 2,051\,s & 93 & 331+226 & 111\,ms & 7.3\GB & m.o. & 22.9\,s & 2.6\,s \\
spg\_200\_316 & cellular-automata & 51\MB & 242\MB & 51\MB & 15 & 524\,s & 97 & 329+315 & 1,420\,ms & 11.3\GB & m.o. & 13.4\,s & 1.4\,s \\
x9-08014.sat.sanitized & hamiltonian & 44\KB & 243\MB & 184\MB & 95 & 2,586\,s & 71 & 331+116 & 25\,ms & 7.3\GB & m.o. & 26.2\,s & 3.7\,s \\
SCPC-500-9 & set-covering & 380\KB & 247\MB & 186\MB & 94 & 2,689\,s & 69 & 329+186 & 51\,ms & 7.3\GB & m.o. & 25.8\,s & 3.1\,s \\
div-mitern174 & circuit-equivalence-checking & 174\KB & 249\MB & 151\MB & 78 & 2,069\,s & 73 & 325+155 & 32\,ms & 7.2\GB & m.o. & 18.4\,s & 2.5\,s \\
pb\_300\_10\_lb\_06 & scheduling & 11\MB & 273\MB & 87\MB & 27 & 835\,s & 104 & 328+275 & 412\,ms & 7.8\GB & m.o. & 7.4\,s & 1.1\,s \\
shuffling-1-s176933028\ldots & planning & 350\KB & 273\MB & 48\MB & 21 & 612\,s & 78 & 326+166 & 42\,ms & 7.0\GB & m.o. & 4.3\,s & 942\,ms \\
sin-mitern29 & circuit-equivalence-checking & 655\KB & 274\MB & 198\MB & 100 & 2,610\,s & 76 & 326+188 & 52\,ms & 7.3\GB & m.o. & 25.4\,s & 3.1\,s \\
SCPC-500-2 & set-covering & 382\KB & 307\MB & 240\MB & 121 & 3,832\,s & 63 & 330+182 & 51\,ms & 7.4\GB & m.o. & 37.7\,s & 5.2\,s \\
j3037\_10\_mdd\_bm1 & scheduling & 1.0\MB & 310\MB & 161\MB & 68 & 1,918\,s & 84 & 328+209 & 72\,ms & 7.2\GB & m.o. & 18.5\,s & 2.5\,s \\
mp1-klieber2017s-1000-\ldots & crafted-cec & 236\KB & 316\MB & 48\MB & 25 & 746\,s & 65 & 327+168 & 39\,ms & 7.0\GB & m.o. & 4.7\,s & 791\,ms \\
mp1-tri\_ali\_s11\_c35\_ba\ldots & cardinality-constraints & 24\KB & 320\MB & 203\MB & 111 & 3,465\,s & 59 & 328+117 & 26\,ms & 7.3\GB & m.o. & 30.1\,s & 3.9\,s \\
mp1-ps\_5000\_21250\_3\_0\_\ldots & popularity-similarity & 352\KB & 328\MB & 229\MB & 116 & 2,871\,s & 80 & 328+169 & 47\,ms & 7.4\GB & m.o. & 30.2\,s & 3.9\,s \\
6s268r\_Iter94 & hardware-model-checking & 35\MB & 350\MB & 14\MB & 1 & 272\,s & 50 & 327+325 & 1,536\,ms & 7.1\GB & 86.0\,s & 8.9\,s & 682\,ms \\
bp4\_BC012\_CSO\_IXA\_LP.n\ldots & belpyramid-puzzle & 24\MB & 362\MB & 114\MB & 38 & 1,153\,s & 99 & 329+293 & 791\,ms & 9.5\GB & m.o. & 16.4\,s & 1.8\,s \\
oddball\_13\_5\_ttf.norma\ldots & oddball-weighing & 3.3\MB & 380\MB & 340\MB & 149 & 4,037\,s & 84 & 328+246 & 199\,ms & 7.5\GB & m.o. & 19.9\,s & 4.8\,s \\
mchess16-mixed-25perce\ldots & mutilated-chessboard & 15\KB & 386\MB & 135\MB & 74 & 2,564\,s & 53 & 328+103 & 36\,ms & 7.1\GB & m.o. & 21.1\,s & 2.9\,s \\
mchess16-mixed-45perce\ldots & mutilated-chessboard & 16\KB & 386\MB & 125\MB & 64 & 2,303\,s & 54 & 328+104 & 32\,ms & 7.1\GB & m.o. & 12.1\,s & 2.0\,s \\
mchess\_15 & mutilated-chessboard & 17\KB & 413\MB & 155\MB & 97 & 3,443\,s & 45 & 327+104 & 26\,ms & 7.2\GB & m.o. & 22.9\,s & 2.9\,s \\
spg\_200\_317 & cellular-automata & 70\MB & 438\MB & 72\MB & 20 & 996\,s & 73 & 326+346 & 2,743\,ms & 13.5\GB & m.o. & 19.6\,s & 1.6\,s \\
sin-mitern28 & circuit-equivalence-checking & 986\KB & 457\MB & 292\MB & 142 & 3,904\,s & 75 & 327+209 & 75\,ms & 7.5\GB & m.o. & 37.9\,s & 4.3\,s \\
edit\_distance041\_183 & edit-distance & 8.6\MB & 460\MB & 187\MB & 79 & 2,218\,s & 84 & 329+268 & 467\,ms & 7.9\GB & m.o. & 22.7\,s & 2.5\,s \\
oddball\_26\_5\_ttf.norma\ldots & oddball-weighing & 14\MB & 469\MB & 337\MB & 129 & 3,743\,s & 90 & 325+298 & 724\,ms & 9.8\GB & m.o. & 19.6\,s & 4.5\,s \\
post-cbmc-aes-ee-r2 & cryptography-cbmc & 33\MB & 484\MB & 238\MB & 58 & 1,505\,s & 158 & 327+323 & 1,300\,ms & 13.1\GB & m.o. & 41.7\,s & 3.8\,s \\
sqrt-mitern172 & circuit-equivalence-checking & 195\KB & 504\MB & 303\MB & 171 & 4,586\,s & 66 & 327+167 & 48\,ms & 7.5\GB & m.o. & 44.2\,s & 5.5\,s \\
mp1-klieber2017s-1000-\ldots & crafted-cec & 266\KB & 509\MB & 2.8\MB & 1 & 154\,s & 18 & 327+167 & 42\,ms & 2.6\GB & 11.6\,s & 199\,ms & 78\,ms \\
aes\_decry\_2\_rounds.deb\ldots & cryptography-cbmc & 34\MB & 531\MB & 253\MB & 67 & 1,766\,s & 143 & 328+324 & 1,371\,ms & 13.1\GB & m.o. & 46.3\,s & 3.9\,s \\
mchess16-mixed-35perce\ldots & mutilated-chessboard & 15\KB & 545\MB & 202\MB & 109 & 3,911\,s & 52 & 331+103 & 24\,ms & 7.3\GB & m.o. & 28.5\,s & 3.3\,s \\
manol-pipe-g10bid\_i & hardware-verification & 15\MB & 548\MB & 73\MB & 17 & 616\,s & 118 & 330+271 & 466\,ms & 6.9\GB & m.o. & 9.1\,s & 1.2\,s \\
bp4\_BC012\_CSO\_AM\_IXA.n\ldots & belpyramid-puzzle & 23\MB & 572\MB & 186\MB & 71 & 1,975\,s & 94 & 328+300 & 748\,ms & 9.6\GB & m.o. & 25.2\,s & 2.6\,s \\
SCPC-500-16 & set-covering & 385\KB & 626\MB & 486\MB & 244 & 6,729\,s & 72 & 323+186 & 47\,ms & 7.9\GB & m.o. & 72.3\,s & 9.7\,s \\
bp4\_AM\_IXA\_FPBLE.norma\ldots & belpyramid-puzzle & 17\MB & 647\MB & 228\MB & 86 & 2,541\,s & 90 & 327+295 & 720\,ms & 9.6\GB & m.o. & 30.6\,s & 3.3\,s \\
ER\_500\_40\_2.apx\_0 & argumentation & 1.6\MB & 649\MB & 514\MB & 253 & 5,835\,s & 88 & 326+229 & 111\,ms & 7.9\GB & m.o. & 67.7\,s & 8.2\,s \\
sudoku-N30-27 & sudoku & 46\MB & 654\MB & 52\MB & 11 & 425\,s & 122 & 328+319 & 1,383\,ms & 10.1\GB & m.o. & 15.1\,s & 1.2\,s \\
mchess\_16 & mutilated-chessboard & 20\KB & 668\MB & 75\MB & 45 & 1,447\,s & 52 & 327+103 & 24\,ms & 7.1\GB & m.o. & 7.9\,s & 1.4\,s \\
1-ET-256-K-70.sanitized & independent-set & 7.7\MB & 711\MB & 142\MB & 63 & 1,790\,s & 79 & 329+272 & 379\,ms & 7.9\GB & m.o. & 19.8\,s & 2.4\,s \\
sudoku-N30-28 & sudoku & 46\MB & 725\MB & 87\MB & 28 & 795\,s & 109 & 328+321 & 1,481\,ms & 12.8\GB & m.o. & 17.8\,s & 1.6\,s \\
hid-uns-enc-6-1-0-0-0-\ldots & hidoku & 133\KB & 744\MB & 427\MB & 226 & 6,308\,s & 68 & 327+150 & 32\,ms & 7.7\GB & m.o. & 29.7\,s & 6.4\,s \\
at-least-two-traffic\_b\ldots & at-least-two-sol & 41\MB & 773\MB & 602\MB & 222 & 5,163\,s & 117 & 329+320 & 1,339\,ms & 13.6\GB & m.o. & 39.9\,s & 10.2\,s \\
\bottomrule
\end{tabular}}
\end{table}

\begin{table}[p]
\centering
\caption{\Cref{tab:satcomp-all}, part 3 of 3, and the 7 instances that exceed the memory.}
\setlength{\tabcolsep}{1.6pt}
\scriptsize
\resizebox{\textwidth}{!}{%
\begin{tabular}{@{}llrrrrrrrrrrrr@{}}
\toprule
Instance & Family & CNF & LRAT & Trim. & $k$ & Time & KB/s & Proof (KB) & Verify & Mem. & Mono & cake\_lpr & lrat-check \\
\midrule
veer\_axi\_yosyshq\_appno\ldots & hardware-model-checking & 28\MB & 793\MB & 313\MB & 57 & 1,452\,s & 216 & 328+294 & 854\,ms & 9.9\GB & m.o. & 57.3\,s & 4.4\,s \\
73.smt2 & bitvector & 4.3\MB & 833\MB & 523\MB & 236 & 6,712\,s & 78 & 329+248 & 195\,ms & 7.8\GB & m.o. & 72.2\,s & 8.9\,s \\
hwb-n24-02-S786928571.\ldots & miter & 12\KB & 839\MB & 508\MB & 327 & 9,857\,s & 51 & 327+102 & 25\,ms & 7.9\GB & m.o. & 41.6\,s & 9.4\,s \\
div-mitern171 & circuit-equivalence-checking & 236\KB & 840\MB & 469\MB & 249 & 6,263\,s & 75 & 327+170 & 40\,ms & 7.7\GB & m.o. & 50.3\,s & 10.6\,s \\
traffic\_kkb\_unknown & scheduling & 18\MB & 851\MB & 668\MB & 259 & 5,606\,s & 119 & 330+299 & 712\,ms & 10.4\GB & m.o. & 31.1\,s & 9.8\,s \\
beempgsol2b1 & miter & 973\KB & 939\MB & 99\MB & 41 & 1,090\,s & 91 & 329+210 & 72\,ms & 7.1\GB & m.o. & 8.9\,s & 1.3\,s \\
oddball\_24\_5\_ttf.norma\ldots & oddball-weighing & 12\MB & 941\MB & 775\MB & 307 & 8,903\,s & 87 & 328+276 & 447\,ms & 8.8\GB & m.o. & 60.7\,s & 10.5\,s \\
sp4-33-bin-nons-flat-noid & minimal-superpermutation & 63\KB & 966\MB & 872\MB & 505 & 9,806\,s & 89 & 330+132 & 29\,ms & 8.7\GB & m.o. & 34.7\,s & 12.8\,s \\
aaai10-planning-ipc5-p\ldots & planning & 4.7\MB & 998\MB & 467\MB & 207 & 5,469\,s & 85 & 325+248 & 214\,ms & 7.7\GB & m.o. & 37.1\,s & 7.8\,s \\
constraints\_16\_0.5\_1.s\ldots & quantum-kochen-specker & 19\MB & 1.0\GB & 777\MB & 455 & 3.1\,h & 70 & 327+325 & 1,185\,ms & 8.1\GB & m.o. & 78.6\,s & 13.0\,s \\
x9-09004.sat.sanitized & hamiltonian & 50\KB & 1.0\GB & 638\MB & 332 & 2.8\,h & 64 & 329+131 & 29\,ms & 8.1\GB & m.o. & 93.1\,s & 15.3\,s \\
constraints\_16\_0.4\_1.s\ldots & quantum-kochen-specker & 15\MB & 1.0\GB & 788\MB & 458 & 9,236\,s & 85 & 328+296 & 630\,ms & 10.7\GB & m.o. & 38.2\,s & 11.7\,s \\
size\_4\_4\_4\_i4096\_r8 & tensors & 59\KB & 1.1\GB & 642\MB & 357 & 8,124\,s & 79 & 325+130 & 29\,ms & 8.0\GB & m.o. & 29.4\,s & 10.2\,s \\
randomG-B-Mix-n15-d05 & perfect-matching & 8.8\KB & 1.2\GB & 1.1\GB & 641 & 4.8\,h & 66 & 328+86 & 23\,ms & 9.1\GB & m.o. & 88.2\,s & 23.6\,s \\
mp1-klieber2017s-1600-\ldots & crafted-cec & 382\KB & 1.2\GB & 709\MB & 383 & 2.8\,h & 70 & 327+169 & 39\,ms & 8.3\GB & m.o. & 85.2\,s & 14.6\,s \\
hid-uns-enc-6-1-0-0-0-\ldots & hidoku & 133\KB & 1.3\GB & 729\MB & 405 & 9,745\,s & 75 & 328+152 & 39\,ms & 8.2\GB & m.o. & 30.9\,s & 10.5\,s \\
1-TC-256-K-68.sanitized & independent-set & 7.4\MB & 1.3\GB & 484\MB & 227 & 6,459\,s & 75 & 331+275 & 382\,ms & 8.4\GB & m.o. & 58.6\,s & 7.9\,s \\
w19-20.0 & lam-discrete-geometry & 54\MB & 1.4\GB & 847\MB & 325 & 8,582\,s & 99 & 330+316 & 1,526\,ms & 7.9\GB & m.o. & 72.4\,s & 12.4\,s \\
6s130-opt & miter & 2.4\MB & 1.4\GB & 252\MB & 105 & 3,327\,s & 76 & 325+225 & 136\,ms & 7.3\GB & m.o. & 33.3\,s & 4.1\,s \\
oddball\_24\_4\_ttf.norma\ldots & oddball-weighing & 3.5\MB & 1.5\GB & 1.3\GB & 513 & 3.2\,h & 107 & 329+250 & 195\,ms & 8.9\GB & m.o. & 48.2\,s & 16.5\,s \\
bp4\_TCO\_CSO\_LP\_FPBLE\_Z\ldots & belpyramid-puzzle & 9.4\MB & 1.6\GB & 1.2\GB & 470 & 2.9\,h & 115 & 330+280 & 380\,ms & 9.5\GB & m.o. & 44.9\,s & 15.3\,s \\
pcmax-scheduling-m13-2\ldots & scheduling & 212\KB & 1.7\GB & 1.2\GB & 626 & 4.5\,h & 76 & 327+170 & 37\,ms & 9.0\GB & m.o. & 65.8\,s & 21.5\,s \\
w19-8.0 & lam-discrete-geometry & 42\MB & 1.7\GB & 1.1\GB & 448 & 3.3\,h & 95 & 329+318 & 1,480\,ms & 8.3\GB & m.o. & 80.0\,s & 17.8\,s \\
1-ET-256-K-65.sanitized & independent-set & 6.9\MB & 1.7\GB & 644\MB & 315 & 7,376\,s & 87 & 329+245 & 229\,ms & 8.0\GB & m.o. & 68.9\,s & 10.5\,s \\
mchess18-mixed-45perce\ldots & mutilated-chessboard & 21\KB & 1.8\GB & 100\MB & 46 & 1,661\,s & 60 & 326+100 & 27\,ms & 7.1\GB & m.o. & 11.3\,s & 1.7\,s \\
homer11.shuffled & fpga-routing & 12\KB & 1.8\GB & 1.1\GB & 581 & 4.5\,h & 68 & 328+101 & 25\,ms & 9.2\GB & m.o. & 47.1\,s & 24.1\,s \\
rphp4\_065\_shuffled & relativized-pigeon-hole & 129\KB & 1.9\GB & 1.6\GB & 837 & 6.6\,h & 68 & 327+152 & 32\,ms & 10.0\GB & m.o. & 110.3\,s & 27.8\,s \\
constraints\_16\_0.3\_1.s\ldots & quantum-kochen-specker & 5.8\MB & 2.1\GB & 1.6\GB & 954 & 5.3\,h & 86 & 327+275 & 327\,ms & 10.5\GB & m.o. & 64.0\,s & 22.4\,s \\
hid-uns-enc-6-1-0-0-0-\ldots & hidoku & 133\KB & 2.2\GB & 1.0\GB & 570 & 4.7\,h & 61 & 329+151 & 35\,ms & 8.7\GB & m.o. & 88.5\,s & 18.7\,s \\
ER\_500\_30\_3.apx\_1\_DC-ST & argumentation & 1.4\MB & 2.3\GB & 1.9\GB & 942 & 6.6\,h & 81 & 327+227 & 115\,ms & 10.5\GB & m.o. & 109.5\,s & 31.8\,s \\
grs-32-64 & grs-fp-comm & 5.0\MB & 2.4\GB & 1.6\GB & 521 & 3.0\,h & 145 & 327+252 & 214\,ms & 9.1\GB & m.o. & 50.0\,s & 16.3\,s \\
bv-term-small-rw\_1159.\ldots & bitvector & 342\KB & 2.7\GB & 48\MB & 25 & 677\,s & 71 & 327+166 & 40\,ms & 7.0\GB & m.o. & 3.5\,s & 826\,ms \\
reconf20\_50\_grid10\_3\_6844 & independent-set-reconfiguration & 12\MB & 3.3\GB & 169\MB & 69 & 2,039\,s & 83 & 329+272 & 434\,ms & 7.9\GB & m.o. & 18.7\,s & 2.3\,s \\
ablmulub16x4o & miter & 122\KB & 3.3\GB & 2.4\GB & 1401 & 9.4\,h & 72 & 325+152 & 32\,ms & 11.2\GB & m.o. & 97.5\,s & 36.9\,s \\
asconhashv12\_opt64\_H6\_\ldots & cryptography-ascon & 6.1\MB & 3.8\GB & 3.7\GB & 1829 & 11.0\,h & 94 & 329+249 & 212\,ms & 10.4\GB & m.o. & 142.7\,s & 42.3\,s \\
asconhashv12\_opt64\_H7\_\ldots & cryptography-ascon & 6.1\MB & 3.9\GB & 3.8\GB & 1854 & 12.1\,h & 87 & 328+249 & 227\,ms & 10.1\GB & m.o. & 171.0\,s & 53.9\,s \\
asconhashv12\_opt64\_H5\_\ldots & cryptography-ascon & 6.1\MB & 4.0\GB & 3.8\GB & 1869 & 12.0\,h & 88 & 329+252 & 222\,ms & 10.8\GB & m.o. & 187.5\,s & 46.7\,s \\
grs-64-64 & grs-fp-comm & 7.1\MB & 4.1\GB & 2.6\GB & 808 & 5.4\,h & 133 & 326+249 & 233\,ms & 10.5\GB & m.o. & 98.7\,s & 32.4\,s \\
\midrule
\multicolumn{2}{@{}l}{crafted\_n10\_d6\_c4\_num8} & 172\MB & 629\MB & 318\MB & \multicolumn{9}{l}{out of memory (15\GB)} \\
\multicolumn{2}{@{}l}{constraints\_17\_0.5\_2.s\ldots} & 48\MB & 731\MB & 281\MB & \multicolumn{9}{l}{out of memory (15\GB)} \\
\multicolumn{2}{@{}l}{ncc\_none\_12477\_5\_3\_3\_0\ldots} & 87\MB & 394\MB & 138\MB & \multicolumn{9}{l}{out of memory (15\GB)} \\
\multicolumn{2}{@{}l}{ncc\_none\_7047\_6\_3\_3\_0\_\ldots} & 136\MB & 698\MB & 166\MB & \multicolumn{9}{l}{out of memory (15\GB)} \\
\multicolumn{2}{@{}l}{crafted\_n10\_d6\_c4\_num15} & 171\MB & 564\MB & 334\MB & \multicolumn{9}{l}{out of memory (15\GB)} \\
\multicolumn{2}{@{}l}{crafted\_n12\_d6\_c4\_num23} & 246\MB & 1.7\GB & 1.1\GB & \multicolumn{9}{l}{out of memory (15\GB)} \\
\multicolumn{2}{@{}l}{aws-encryption-sdk-c:a\ldots} & 484\MB & 2.9\GB & 642\MB & \multicolumn{9}{l}{out of memory (15\GB)} \\
\bottomrule
\end{tabular}}
\end{table}

\end{document}